\documentclass[preprint,aps,pra,showpacs,floatfix,superscriptaddress, 12pt]{revtex4-1}

\usepackage[utf8]{inputenc}
\usepackage[english]{babel}
\usepackage{tikz}
\usepackage{geometry}
\usepackage{array}
\usepackage{siunitx}
\usepackage{graphicx}
\usepackage{amsmath}
\usepackage{amsfonts}
\usepackage{amssymb}
\usepackage{amsthm}
\usepackage{bm}
\usepackage{xcolor}

\usepackage[colorlinks=true, linkcolor=blue, citecolor=blue, urlcolor=blue]{hyperref}
\usepackage{color}
\definecolor{BLUE}{rgb}{0.0,0.0,1.0}

\usepackage{soul}
\soulregister\cite7
\soulregister\ref7

\newcommand{\gbb}{g^{(2)}}
\newcommand{\gbbb}{g^{(3)}}
\newcommand{\gBBB}{g^{(3)}}
\newcommand{\gBBBint}{ g^{(3)}_{\mathrm{int}}}

\newcommand{\exstm}{${}^2 {P}_{1/2}~$}
\newcommand{\grstm}{${}^2 {S}_{1/2}~$}

\newcommand{\gBBlo}{ g^{(2)}_{{0}}}

\newcommand{\dgBBintz}{\Delta g^{(2)}_{\mathrm{1ph}}}

\newcommand{\balpha}{{\mbox{\boldmath$\alpha$}}}

\newcommand{\be}{\begin{eqnarray}}
\newcommand{\ee}{\end{eqnarray}}

\newcommand{\bfB}{{\bf B}}

\newcommand{\bfp}{{\bf p}}
\newcommand{\bfr}{{\bf r}}

\newcommand{\ket}[1]{\ensuremath{\left|{#1}\right\rangle}}

\newcommand{\matrixel}[3]{\langle #1 | #2 | #3 \rangle}
\newcommand{\gBB}{g^{(2)}}

\newcommand{\gBBint}{\gBB{\mathrm{int}}}

\newcommand{\dgintz}{\Delta g_{\mathrm{1ph}}}

\newcommand{\dgBBB}[1]{\Delta g^{(3)}_{#1}}
\newcommand{\gBBBlo}{g^{(3)}_{0}}

\newcommand{\dgBBBintz}{\dgBBB{\mathrm{1ph}}}

\newcommand{\mub}{\mu_\textrm{B}}

\newcommand{\Umag}{U_{\textrm{m}}}

\newcommand{\Vnuc}{V_{\textrm{nuc}}}

\newcommand{\weps}{\tilde{\varepsilon}}
\newcommand{\wa}{\tilde{a}}

\newcommand{\Vmagn}{V_\textrm{m}}

\newcommand{\Vscr}{V_{\mathrm{scr}}}

\newcommand{\deps}[2]{(\varepsilon_{#1} - \varepsilon_{#2})}

\AtBeginDocument{%

}
\newcommand{\ZeemanPotentials}{Coulomb (Coul), core-Hartree (CH), Kohn--Sham (KS), Dirac--Slater (DS), and Dirac--Hartree (DH)}
\newcommand{\ZeemanSpread}{The spread of the results obtained with different screening potentials allows one to estimate the uncalculated higher-order interelectronic-interaction contributions.}
\newcommand{\ZeemanScreening}{CH, KS, DS, and DH}
\newcommand{\ZeemanReference}{KS}
\newcommand{\ZeemanQuadSym}{For the state with negative projection the quadratic coefficient is the same, $g^{(2)}(-m) = g^{(2)}(m)$.}
\newcommand{\ZeemanCubSym}{For the state with negative projection the cubic coefficient changes sign, $g^{(3)}(-m) = -g^{(3)}(m)$.}
\begin{document}

\title{Interelectronic-interaction corrections to the quadratic and cubic Zeeman effects in lithium-like ions}

\author{V.~A.~Agababaev}
\affiliation{HSE University, St. Petersburg 194100 Russia}
%
\author{A.~D.~Moshkin}
\affiliation{St.~Petersburg State University,  St. Petersburg 199034 Russia}
\affiliation{Petersburg Nuclear Physics Institute named by B. P. Konstantinov of
National Research Centre ``Kurchatov Institute'', Gatchina 188300 Russia}

\author{A.~V.~Volotka}
\affiliation{ITMO University, St. Petersburg 197101 Russia}

\author{D.~A.~Glazov}
\affiliation{Petersburg Nuclear Physics Institute named by B. P. Konstantinov of
National Research Centre ``Kurchatov Institute'', Gatchina 188300 Russia}
\affiliation{ITMO University, St. Petersburg 197101 Russia}

\begin{abstract}
The quadratic and cubic Zeeman effects are calculated for the ground $(1s)^2 2s\,^2S_{1/2}$ state and the excited $(1s)^2 2p\,^2P_{1/2}$ and $(1s)^2 2p\,^2P_{3/2}$ states of lithium-like ions in the range $Z = 6$--$92$. The calculations are performed to all orders in $\alpha Z$ and include the negative-energy continuum. The leading contributions are obtained with several screening potentials, and the interelectronic-interaction correction of first order in $1/Z$ is evaluated as the one-photon-exchange contribution. This correction is calculated with the field-dressed orbitals and energies and differentiated numerically with respect to the magnetic field, which avoids the lengthy explicit perturbation-theory formulas for the cubic effect. The plateau of the finite-difference formulas is analyzed, and its limits are related to the truncation of the perturbative scheme and to the round-off noise. The relative numerical uncertainty of the derivatives does not exceed $2\cdot10^{-8}$ with the Coulomb potential and $2 \cdot10^{-6}$ with the screening potentials. For the linear and quadratic effects, the results agree with independent calculations based on explicit formulas. For the cubic effect, they agree with an independent calculation based on a different approach. The one-photon-exchange correction substantially reduces the dependence of the results on the screening potential. The results are also presented as field-dependent corrections to the $g$ factor and are relevant for the interpretation of high-precision measurements of the $g$ factor and of the fine-structure transition energies in lithium-like ions.
\end{abstract}
%
%
\maketitle
\section{Introduction}
\label{sec:intro}

Precision studies of the Zeeman effect in highly charged ions have advanced considerably over the last two decades~\cite{shabaev:15:jpcrd, sturm:17:a, Glazov:2023:atoms}. The bound-electron $g$ factor, which governs the linear Zeeman splitting, has become one of the most sensitive probes of bound-state quantum electrodynamics (QED) in strong fields. The joint theoretical and experimental effort for light hydrogen-like ions has yielded the most accurate value of the electron mass to date~\cite{sturm:14:n, CODATA:2025:025002}. Further progress is expected to provide an independent determination of the fine-structure constant $\alpha$~\cite{shabaev:06:prl, yerokhin:16:prl}, tests of QED beyond the Furry picture in the strong-coupling regime~\cite{shabaev:17:prl, malyshev:17:jetpl, Shabaev:18:pra}, access to nuclear magnetic moments and nuclear radii~\cite{Quint:2008:032517, yerokhin:11:prl, Sailer:2022:nature}, and searches for physics beyond the Standard Model~\cite{Debierre:2020:PLB, Debierre:2022:PRA, Sailer:2022:nature, Akulov:2025:52}. It has also been shown that the ground-state $g$ factor of hydrogen- and lithium-like $^{229}$Th gives access to the M1 transition probability between the isomeric and the ground nuclear states~\cite{Shabaev:2022:prl}.

The experimental precision of the $g$-factor measurements in Penning traps has reached the level of $10^{-10}$--$10^{-11}$ for light hydrogen-like ions~\cite{haeffner:00:prl, verdu:04:prl, sturm:11:prl, sturm:13:pra, Heisse:2023:PRL} and $10^{-9}$--$10^{-10}$ for lithium-like silicon~\cite{wagner:13:prl, glazov:19:prl} and calcium~\cite{koehler:16:nc}. Within the ALPHATRAP project, these studies have been extended to the heaviest systems measured so far, hydrogen-, lithium-, and boron-like tin~\cite{Morgner:23:nature, Morgner:2025:Science, Morgner:2025:PRL}, where the lithium-like result provides a stringent test of the interelectronic-interaction contributions~\cite{Morgner:2025:Science}. The specific differences of $g$ factors of few-electron ions, which suppress the finite-nuclear-size uncertainty, remain a key tool in this comparison~\cite{Shabaev:2002:062104, volotka:14:prl-np}. For excited states, the $g$ factor of the $2p_{3/2}$ level in boron-like argon $^{40}\mathrm{Ar}^{13+}$ was determined by laser spectroscopy in a Penning trap~\cite{Egl:2019:PRL} and subsequently improved to a few parts in $10^{-6}$ by quantum-logic spectroscopy~\cite{Micke:2020:Nature}; the same technique has recently been applied to carbon-like calcium $\mathrm{Ca}^{14+}$~\cite{Spiess:2025:PRL}, and an even more accurate value for $^{40}\mathrm{Ar}^{13+}$ has been extracted within the development of an optical clock based on this ion~\cite{King:2022:nature}.

Nonlinear contributions to the Zeeman splitting have been studied for more than eight decades, starting from the observation by Jenkins and Segr\'e~\cite{jenkins:pr:1939} and its quantum-mechanical interpretation by Schiff and Snyder~\cite{shiff:pr:1939}. They are of primary importance in astrophysics, where the fields of magnetic white dwarfs and magnetars make the linear approximation inapplicable~\cite{Ivanov:2022:PRE, Crutcher:2019:FASS}, and in atomic-clock and interferometry engineering, where the residual quadratic shift has to be evaluated and subtracted for the clock transitions~\cite{Godun:2014:PRL, Brewer:2019:PRA, Aeppli:2024:PRL, Qiao:2024:PRX, Ji:2024:PRA}. In highly charged ions, the nonlinear effects are strongly enhanced for closely spaced levels of the same parity which are admixed by the external field, in particular for the fine-structure doublet $2p_{1/2}$--$2p_{3/2}$ in lithium- and boron-like ions~\cite{lindenfels:13:pra, glazov:13:ps, Gilles:2024:PRA}. In the Penning-trap experiments with boron-like argon, both the second- and the third-order 
contributions had to be taken into account in the analysis of the measured frequencies~\cite{Arapoglou:2019:PRL, Egl:2019:PRL}, and the field-dependent shift has been directly accessed in carbon-like calcium~\cite{Spiess:2025:PRL}. The forthcoming laser-microwave double-resonance measurements also rely on the theoretical knowledge of these terms~\cite{Quint:2008:032517, lindenfels:13:pra, vogel:18:ap}.

Theoretical studies of the $g$ factor of lithium-like ions have reached the level of $10^{-9}$--$10^{-10}$ owing to the rigorous treatment of the interelectronic interaction and of the screened QED corrections~\cite{volotka:14:prl, yerokhin:17:pra, kosheleva:22:prl, Zinenko:2023:pra}, and have recently been extended to the excited $2p_j$ states~\cite{zinenko:25}. The nonlinear Zeeman effect in few-electron ions has been considered in Refs.~\cite{lindenfels:13:pra, glazov:13:ps, Agababaev:17:NIMB, Varentsova:17:NIMB, varentsova:18:pra}. The third-order (cubic) effect was first evaluated for hydrogen-, lithium-, and boron-like ions within the independent-electron approximation with effective screening potentials~\cite{Varentsova:17:NIMB}, and later the one-photon-exchange correction to the second- and third-order contributions was obtained for boron-like ions to all orders in $\alpha Z$~\cite{varentsova:18:pra}. The first-order QED correction to the quadratic Zeeman effect has been considered recently for the $1s$, $2s$, and $2p_{1/2}$ states of hydrogen-like ions~\cite{Agababaev:2025:PRA}. In our study of the $g$ factor of the excited $2p_j$ states of lithium-like ions~\cite{zinenko:25}, the nonlinear contributions were included in the leading order only. Meanwhile, the cubic term is inversely proportional to the square of the fine-structure interval, which is itself strongly affected by the electron-electron interaction~\cite{Artemyev:2013:032518}, so that the correlation corrections enter the nonlinear contributions in an amplified manner. The spread of the values obtained with different screening potentials indicates that the independent-electron approximation is insufficient and that a rigorous treatment of the interelectronic interaction is required.

In the present work, we evaluate the interelectronic-interaction correction of the first order in $1/Z$ to the quadratic and cubic Zeeman effects for the $(1s)^2 2s\, ^2S_{1/2}$, $(1s)^2 2p\, ^2P_{1/2}$, and $(1s)^2 2p\, ^2P_{3/2}$ states of lithium-like ions. The one-photon-exchange contribution is derived within the rigorous QED approach, i.e., to all orders in $\alpha Z$, by means of the two-time Green's function method~\cite{Shabaev:02:pr}. The Dirac equation is solved with the finite basis set constructed from B-splines within the dual-kinetic-balance approach~\cite{Johnson:1988:307, Sapirstein:1996:JPB, shabaev:04:prl}. The higher-order correlation effects are taken into account approximately by including the effective screening potentials in the zeroth-order Hamiltonian (the extended Furry picture); we employ the core-Hartree potential and the family of $x_{\alpha}$ potentials (Kohn-Sham, Dirac-Hartree, and Dirac-Slater, see, e.g., Refs.~\cite{Glazov:2006:330, Sapirstein:2002:042501}). The residual spread of the total values obtained with different starting potentials serves as an estimate of the uncalculated higher-order terms. The quadratic and cubic effects are presented in terms of the field-dependent corrections $\delta^{(2)}g$ and $\delta^{(3)}g$ to the $g$ factor [Eq.~\eqref{eq:geff}] at the magnetic field of $1$~T for the nuclear charge range $Z = 6$--$92$. The results are relevant for the interpretation of the present and forthcoming high-precision measurements of the Zeeman splitting and of the fine-structure transition energies in highly charged ions.

The paper is organized as follows. Section~\ref{sec:theory} presents the basic formalism for the nonlinear Zeeman effect in the independent-electron approximation, including the definition of the nonlinear Zeeman coefficients, their dependence on the projection $m$, and the recursive perturbation-theory scheme. Section~\ref{sec:one-photon-exchange} describes the evaluation of the one-photon-exchange correction with the field-dressed orbitals and energies. Section~\ref{sec:numerical-implementation} describes the numerical procedure, including the partial-wave treatment of the perturbed orbitals and the finite-difference evaluation of the derivatives with respect to the magnetic field. Section~\ref{sec:results} presents and discusses the results for the quadratic and cubic Zeeman effects, and Sec.~\ref{sec:summary} summarizes the work.

Relativistic units ($\hbar = 1$, $c = 1$, $m_e = 1$), the Bohr magneton $\mu_{\rm B} = |e|/2$, and the Heaviside charge units [$\alpha = e^2/(4\pi)$, $e < 0$] are used throughout the paper.

%
%

\section{Theory}
\label{sec:theory}

We consider a lithium-like ion with a spinless nucleus in the ground $(1s)^22s \,^2S_{1/2}$ state and in the excited $(1s)^22p \,^2P_{1/2}$ and  $(1s)^22p \,^2P_{3/2}$ states. 
The ion is placed in a homogeneous magnetic field $\bfB=B \mathbf{e}_z$, which is assumed to be weak, 
$\mub B \ll \Delta E_{\mathrm{FS}}$, where $\Delta E_{\mathrm{FS}}$ is the $2p_{3/2}$--$2p_{1/2}$ fine-structure splitting.

The energy of a many-electron state $\ket{A}$  of an ion placed in a magnetic field can be expanded in powers of $B$,
\begin{equation}
\label{eq:pt1}
E_A = E_A^{(0)} + E_A^{(1)} + E_A^{(2)}+ E_A^{(3)} + \dots,
\end{equation}
where $E_A^{(0)}$ is the energy of the state $|A\rangle$ in the absence of the field, $E_A^{(k)}$ is the contribution of order $B^k$.

We employ the independent-electron approximation, in which the
electrons move in the field of an extended nucleus, described by the potential $\Vnuc(r)$, and an effective, spherically symmetric screening potential $\Vscr(r)$ that does not depend on the external field. The one-electron states are solutions of the Dirac equation
\begin{equation}
\label{eq:dirac}
  [\balpha \cdot \bfp + \beta + \Vnuc(r) + \Vscr(r) ] \ket{a} = \varepsilon_a \ket{a}
\;.
\end{equation}
Here $\balpha$ and $\beta$ are the Dirac matrices.
 
 The interaction of the electron with the magnetic field is described by 
 \begin{equation}
       \Vmagn (\bfr) = \lambda \Umag (\bfr) , \quad \lambda = \mub B, \quad \Umag(\bfr) = [\bfr \times \balpha]_z,  
 \end{equation}
 where $\Umag$ is dimensionless in relativistic units. The parameter $\lambda$ serves as the expansion parameter in what follows.

In the presence of the magnetic field,  the one-electron wave functions $\ket{\wa}$ and energies $\weps_a$ are the eigenfunctions and eigenvalues of the Dirac equation,
\begin{equation}
\label{eq:dirac-magn}
    {\tilde{h}} \,(\lambda) \ket{\wa \,(\lambda)} = \weps_a \,(\lambda)  \ket{\wa \,(\lambda)},
\end{equation}
with the Hamiltonian
\begin{equation}
\label{eq:hamil-magn}
   {\tilde{h}} \,(\lambda) = [\balpha \cdot \bfp + \beta + \Vnuc(r) + \Vscr(r) + \Vmagn (\bfr)] 
\;.
\end{equation}

The operator $\Vmagn$ commutes with $j_z$ and conserves parity, so it mixes only states with the same $m$ and parity. Among these, the closest levels are the fine-structure components 
$2p_{1/2}$ and $2p_{3/2}$, separated by $\Delta E_{\mathrm{FS}} \gg \mub B$. Hence, nondegenerate perturbation theory applies.

In perturbation theory in $\Vmagn$, these quantities are expanded as,
\begin{align}
\label{eq:eps_exp}
    \weps_a \,(\lambda) &= \varepsilon_a + \sum_{k \ge 1} \lambda^k \varepsilon_a^{(k)},\\
    \label{eq:psi_exp}
    \ket{\wa \,(\lambda)}  &= \ket{a} + \sum_{k \ge 1} \lambda^k \ket{a^{(k)}} = \ket{a} + \sum_{k \ge 1} \lambda^k \sum_n \ket{n} \langle n|a^{(k)}\rangle.
\end{align}
Here $\varepsilon_a^{(k)}$ are the expansion coefficients of the energy, $\varepsilon_a^{(0)} \equiv \varepsilon_a$; $\ket{n}$ are the eigenfunctions of the unperturbed Dirac equation \eqref{eq:dirac}. 

The ion state $\ket{A} = \ket{(1s)^2 \wa}$ is a Slater determinant built from eigenfunctions of $\tilde{h}(\lambda)$, where $\ket{\wa}$ denotes the valence-electron state. Since the magnetic field breaks spherical symmetry, only the projection $m$ and parity remain exact quantum numbers. We therefore label $\ket{\wa}$ by the quantum numbers $(n_r \kappa m)$ of the unperturbed state to which it reduces as $\lambda \to 0$, where $n_r$ is the radial quantum number and $\kappa$ is the relativistic angular quantum number. The total energy of the ion is then, identically in $B$,
\begin{equation}
\label{eq:EA}
  E_A = \sum_c \weps_c + \weps_a ,
\end{equation}
where $c$ runs over the two $1s_{1/2}$ core orbitals with $m = \pm 1/2$. Consequently,  $E_A^{(k)} = \lambda^k \big [\sum\limits_c \varepsilon_c^{(k)} + \varepsilon_a^{(k)} \big]$ in every order. The core contribution does not depend on the state of the valence electron. Moreover, for odd $k$ the contributions of the $m=\pm 1/2$ core orbitals cancel, as required by the time-reversal invariance of the closed $J=0$ shell. Thus the core gives only a state-independent shift in even orders, contributes nothing to the linear and cubic terms, and does not affect level splittings or transition energies. 

The Pauli-forbidden terms cancel each other. In second order, the contributions corresponding to the excitation of a core electron into the occupied valence orbital $a$ and to the transition of the valence electron into an occupied core orbital $c$ sum to zero:
\begin{equation}
  -\sum_{c} \frac{|\matrixel{a}{\Umag}{c}|^2}{\deps{c}{a}}
  -\sum_{c} \frac{|\matrixel{c}{\Umag}{a}|^2}{\deps{a}{c}} = 0 ,
\end{equation}
and, as follows from Eq.~(\ref{eq:EA}), the same holds in every order. Hence, these terms can be included in both the core and the valence sums without changing the total energy. Therefore, the corrections $\varepsilon_a^{(k)}$ are evaluated by one-electron perturbation theory with summation over the complete Dirac spectrum, including the core states and the negative-energy continuum. In what follows, we define the $g$ factor and the higher-order coefficients through the valence-electron energy $\weps_a$:
\begin{align}
    g_a m  \quad = ~~ \quad  \left.\frac{d\weps_a(B)}{d(\mub B)}\right|_{B=0} =& ~\varepsilon_a^{(1)},\\
    \gbb_a (m) = \frac{1}{2!} \left.\frac{d^2\weps_a(B)}{d(\mub B)^2}\right|_{B=0} =& ~\varepsilon_a^{(2)},\\
    \gbbb_a (m) = \frac{1}{3!} \left.\frac{d^3\weps_a(B)}{d(\mub B)^3}\right|_{B=0} =& ~\varepsilon_a^{(3)}.
\end{align}

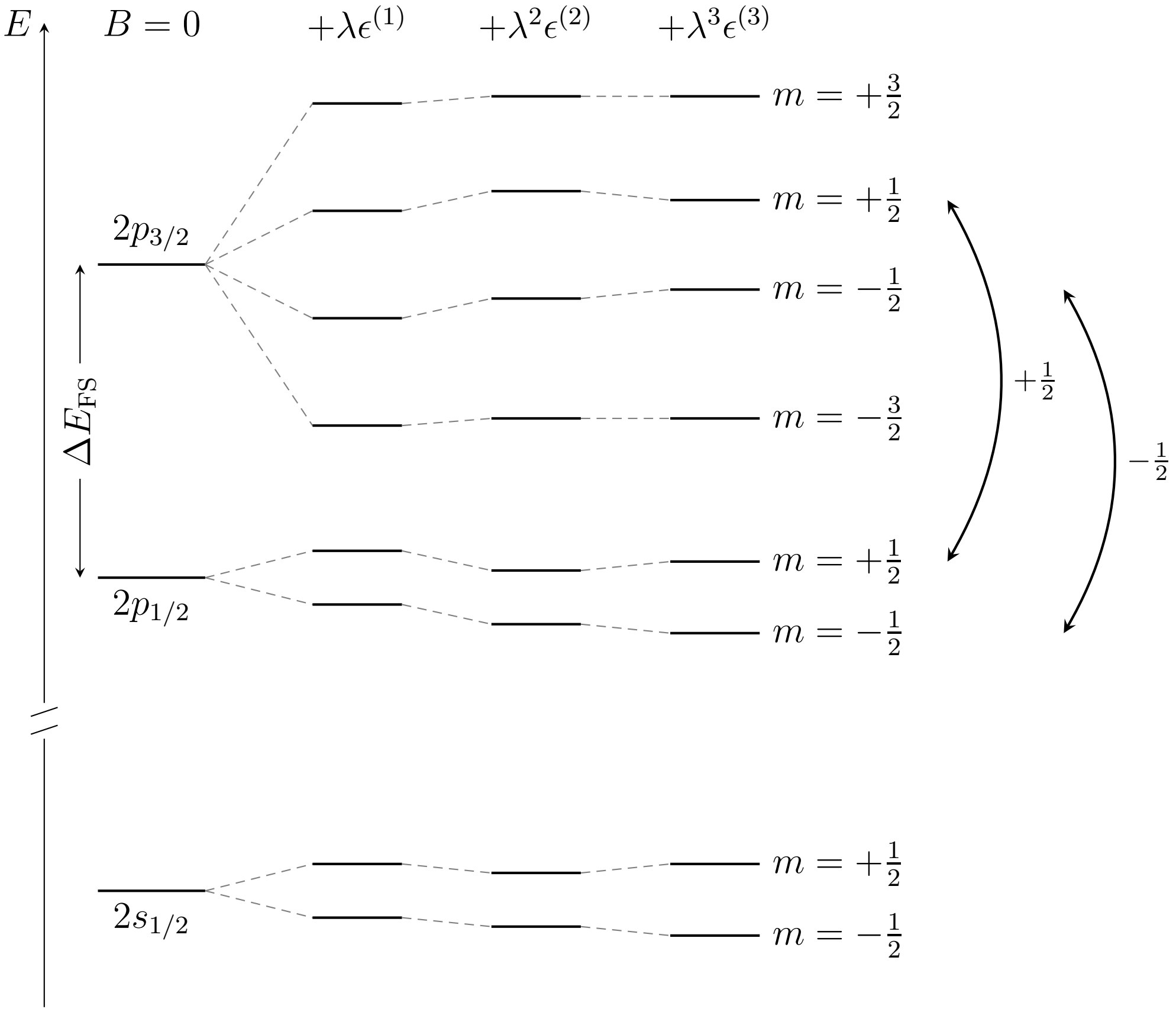
\begin{figure}[htbp]
  \centering
    \begin{tikzpicture}[
    level/.style={thick},
    conn/.style={densely dashed, gray},
    mix/.style={<->, >=stealth, thick, black!70!black},
  ]
  \draw (-0.6,-1.3) -- (-0.6,1.7);
  \draw (-0.75,1.75) -- (-0.45,1.85);
  \draw (-0.75,1.95) -- (-0.45,2.05);
  \draw[->, >=stealth] (-0.6,2.1) -- (-0.6,9.7) node[left, font=\normalsize] {$E$};

  \node[font=\normalsize] at (0.6,9.7) {$B=0$};
  \node[font=\normalsize] at (2.9,9.7) {$+\lambda\epsilon^{(1)}$};
  \node[font=\normalsize] at (4.9,9.7) {$+\lambda^2\epsilon^{(2)}$};
  \node[font=\normalsize] at (6.9,9.7) {$+\lambda^3\epsilon^{(3)}$};

  \draw[level] (0,0)   -- (1.2,0)   node[midway,below,font=\normalsize] {$2s_{1/2}$};
  \draw[level] (0,3.5) -- (1.2,3.5) node[midway,below,font=\normalsize] {$2p_{1/2}$};
  \draw[level] (0,7)   -- (1.2,7)   node[midway,above,font=\normalsize] {$2p_{3/2}$};

  \draw[<->, >=stealth] (-0.2,3.5) -- (-0.2,7)
    node[midway, fill=white, font=\normalsize, rotate=90]
    {$\Delta E_{\mathrm{FS}}$};

  \foreach \y/\a/\b/\c/\m in {
      0/0.3/-0.10/0.1/{+\tfrac12},
      0/-0.3/-0.10/-0.1/{-\tfrac12},
      3.5/0.3/-0.22/0.1/{+\tfrac12},
      3.5/-0.3/-0.22/-0.1/{-\tfrac12},
      7/1.8/0.08/0/{+\tfrac32},
      7/0.6/0.22/-0.1/{+\tfrac12},
      7/-0.6/0.22/0.1/{-\tfrac12},
      7/-1.8/0.08/0/{-\tfrac32}}{
    \pgfmathsetmacro\ya{\y+\a}
    \pgfmathsetmacro\yb{\ya+\b}
    \pgfmathsetmacro\yc{\yb+\c}
    \draw[conn]  (1.2,\y)  -- (2.4,\ya);
    \draw[level] (2.4,\ya) -- (3.4,\ya);
    \draw[conn]  (3.4,\ya) -- (4.4,\yb);
    \draw[level] (4.4,\yb) -- (5.4,\yb);
    \draw[conn]  (5.4,\yb) -- (6.4,\yc);
    \draw[level] (6.4,\yc) -- (7.4,\yc)
      node[right,font=\normalsize] {$m=\m$};
  }

  \draw[mix] (9.5,3.68) to[bend right=30]
    node[right,font=\footnotesize] {$+\tfrac12$} (9.5,7.72);
  \draw[mix] (10.8,2.88) to[bend right=30]
    node[right,font=\footnotesize] {$-\tfrac12$} (10.8,6.72);
\end{tikzpicture}
  \caption{Schematic (not to scale) Zeeman structure of the $2s_{1/2}$, $2p_{1/2}$, and $2p_{3/2}$ levels in magnetic field. The columns show the inclusion of the first-, second-, and third-order contributions; their relative magnitudes are exaggerated for visibility. The energy axis is broken between the $2s$ and $2p$ levels. Arrows indicate the field-induced mixing of the $2p_{1/2}$ and $2p_{3/2}$ sublevels with the same projection $m$, which is enhanced by the small fine-structure denominator $\Delta E_{\mathrm{FS}}$ and dominates the quadratic and cubic effects. The second-order shifts are even in $m$, while the third-order shifts are odd in $m$. The $2s_{1/2}$ sublevels and the $2p_{3/2}$ sublevels with $|m|=3/2$ have no such partner, and their nonlinear shifts are small.}
  \label{fig:zeeman}
\end{figure}

Unlike the linear term, the coefficients $\gbb_a$ and $\gbbb_a$ depend on the projection $m$ in a nontrivial way that cannot be factored out, since the magnetic interaction mixes states with different $j$ (see Fig.~\ref{fig:zeeman}). Their $m$-dependence is, however, constrained by time-reversal symmetry, which implies $\weps_{a,m}(\lambda) = \weps_{a,-m}(-\lambda)$. Consequently, $\varepsilon^{(k)}_{a,-m} = (-1)^k \varepsilon^{(k)}_{a,m}$, i.e., $\gbb_a(-m) = \gbb_a(m)$ and $\gbbb_a(-m) = - \gbbb_a (m)$. Thus, for the $2s$ and $2p_{1/2}$ states each coefficient is characterized by a single value, taken at $m = 1/2$. For the $2p_{3/2}$ state, two independent values are required, corresponding to $|m|=1/2$ and $|m|=3/2$. As illustrated in
Fig.~\ref{fig:zeeman}, the $|m|=3/2$ substate has no fine-structure partner with the same projection, so the quadratic and cubic effects in this substate are suppressed.

The independent-electron treatment above neglects the interelectronic interaction beyond the screening potential. Its leading contribution, which accounts in particular for the polarization of the core by the field and by the valence electron, is state dependent and therefore contributes to $g_a$, $\gbb_a$, and $\gbbb_a$. It is evaluated as the one-photon-exchange correction, including the direct, exchange, and
screening-potential counterterm contributions. Higher-order interelectronic interaction corrections and QED effects are beyond the scope of this work.

The coefficients of the expansions~\eqref{eq:eps_exp} and~\eqref{eq:psi_exp} are evaluated within the recursive formulation of Rayleigh--Schr\"odinger perturbation theory~\cite{Messiah:2014}, which we previously employed for the Zeeman effect in highly charged ions~\cite{varentsova:18:pra}. Referring the reader to Ref.~\cite{varentsova:18:pra} for details, we list only the working formulas. Substituting the expansions into Eq.~\eqref{eq:dirac-magn} and collecting the terms of order $\lambda^k$, $k \ge 1$, one obtains
\begin{align}
\varepsilon_{a}^{(k)} &= \sum_{l}\langle a|\Umag|l\rangle\langle l|a^{(k-1)}\rangle
  - \sum_{q=1}^{k-1}\varepsilon_{a}^{(q)}\langle a|a^{(k-q)}\rangle ,
  \label{eq:rec_eps}\\
\langle n|a^{(k)}\rangle\big|_{n\neq a}
 &= \frac{1}{\varepsilon_{a}-\varepsilon_{n}}
 \Big[\sum_{l}\langle n|\Umag|l\rangle\langle l|a^{(k-1)}\rangle
  - \sum_{q=1}^{k-1}\varepsilon_{a}^{(q)}\langle n|a^{(k-q)}\rangle\Big],
  \label{eq:rec_psi}\\
\langle a|a^{(k)}\rangle
 &= -\frac{1}{2}\sum_{q=1}^{k-1}\sum_{l}
   \langle a^{(q)}|l\rangle\langle l|a^{(k-q)}\rangle ,
  \label{eq:rec_norm}
\end{align}
starting from $\langle n|a^{(0)}\rangle=\delta_{na}$. Equation~\eqref{eq:rec_norm} follows from the normalization $\langle\wa|\wa\rangle=1$ with the phase convention in which $\langle a|a^{(k)}\rangle$ is real. As discussed above, the sums over $l$ and $n$ run over the complete Dirac spectrum, including the core orbitals and the negative-energy continuum. The states degenerate with $a$, i.e., the other $m$ substates of the same level, do not contribute to Eq.~\eqref{eq:rec_psi}, since $\Umag$ conserves $m$. The same recursion applies to the core orbitals $c$. In first order, it gives $\varepsilon_{a}^{(1)}=\langle a|\Umag|a\rangle = g_a m$; in higher orders, it reproduces the standard closed-form perturbation-theory expressions, as verified in Ref.~\cite{varentsova:18:pra}. In what follows, all scalar quantities refer to the valence electron, and the index $a$ is omitted: $\tilde\varepsilon(\lambda) \equiv \tilde\varepsilon_a(\lambda)$, $\varepsilon^{(k)} \equiv \varepsilon_a^{(k)}$, $g \equiv g_a$, $\gbb \equiv \gbb_a$, $\gbbb \equiv \gbbb_a$. The index is retained in the wave functions and matrix elements, where the valence and core orbitals have to be distinguished.

For comparison with experiment, the nonlinear terms are conveniently expressed as field-dependent corrections to the $g$ factor. Writing the field-induced shift of the valence-electron energy as $\tilde\varepsilon(\lambda) - \varepsilon = g_{\mathrm{eff}}(\lambda)\, m \lambda$, we obtain
\begin{equation}
\label{eq:geff}
g_{\mathrm{eff}}(\lambda) = g + \delta^{(2)}g + \delta^{(3)}g + \dots, \qquad
\delta^{(2)}g = \frac{\gbb(m)\,\lambda}{m}, \qquad
\delta^{(3)}g = \frac{\gbbb(m)\,\lambda^2}{m} .
\end{equation}
Owing to the time-reversal symmetry, $\delta^{(3)}g$ is the same for the sublevels $m$ and $-m$, whereas $\delta^{(2)}g$ changes sign. Hence, the quadratic term cancels in the splitting $\tilde\varepsilon_m - \tilde\varepsilon_{-m} = 2m\lambda\,(g + \delta^{(3)}g + \dots)$, which is affected only by the odd orders. The results are given for $B = 1$~T, i.e., $\lambda \approx 1.1328\cdot10^{-10}$ in units of $mc^2$.
%
%

\section{One-photon-exchange correction}
\label{sec:one-photon-exchange}

As discussed in Sec.~\ref{sec:intro}, the independent-electron approximation is insufficient for the nonlinear Zeeman effect. We evaluate the interelectronic-interaction correction of first order in $1/Z$, which is represented by the one-photon-exchange diagrams. 

In the absence of the magnetic field, the one-photon-exchange correction to the energy of the valence electron reads 
\begin{equation}
\label{eq:1ph}
\Delta\varepsilon_{\mathrm{1ph}} = \sum_{c} \Big( \langle a c | I(0) | a c \rangle
- \langle a c | I(\omega_{ac}) | c a \rangle \Big)
- \langle a | \Vscr | a \rangle ,
\end{equation}
where $c$ runs over the two $1s_{1/2}$ core orbitals with $m=\pm 1/2$, $\omega_{ac} = \varepsilon_a - \varepsilon_c$, and the electron--electron interaction operator in the Feynman gauge is
\begin{equation}
\label{eq:I_feynman}
I(\omega, r_{12}) = \alpha\,(1 - \balpha_1 \cdot \balpha_2)\,
\frac{\exp(i|\omega| r_{12})}{r_{12}} .
\end{equation}
The last term in Eq.~\eqref{eq:1ph} is the screening-potential counterterm, which compensates for the inclusion of $\Vscr$ in the Dirac equation~\eqref{eq:dirac}. The one-photon-exchange contributions involving only the core orbitals do not depend on the state of the valence electron and, therefore, do not affect level splittings or transition energies.

In the presence of the magnetic field, the correction is evaluated with the perturbed orbitals and energies, i.e., the eigenfunctions and eigenvalues of $\tilde{h}$ [Eq.~\eqref{eq:dirac-magn}]:
\begin{equation}
\label{eq:1ph_lambda}
\begin{split}
\Delta\tilde\varepsilon_{\mathrm{1ph}}(\lambda) = \sum_{c} \Big(
&\langle \wa \tilde{c} | I(0) | \wa \tilde{c} \rangle
- \langle \wa \tilde{c} | I\big(\tilde{\omega}_{ac}(\lambda)\big) | \tilde{c} \wa \rangle \Big) \\
&- \langle \wa | \Vscr | \wa \rangle ,
\end{split}
\end{equation}
where $\tilde{\omega}_{ac}(\lambda) = \weps_a(\lambda) - \weps_c(\lambda)$. The correction $\Delta\tilde\varepsilon_{\mathrm{1ph}}(\lambda)$ depends on $\lambda$ both through the orbitals and through the photon frequency, and thus contains contributions of all orders in the magnetic field. The correction of order $k$ is obtained by differentiation,
\begin{equation}
\label{eq:1ph_k}
\Delta\varepsilon_{\mathrm{1ph}}^{(k)} \equiv b_k = \frac{1}{k!}
\left.\frac{d^k \Delta\tilde\varepsilon_{\mathrm{1ph}}(\lambda)}{d\lambda^k}\right|_{\lambda = 0} ,
\end{equation}
i.e., $b_k$ are the Taylor coefficients,
\begin{equation}
\label{eq:taylor}
\Delta\tilde\varepsilon_{\mathrm{1ph}}(\lambda) = \sum_{l \ge 0} b_l \lambda^l, \qquad b_0 = \Delta\varepsilon_{\mathrm{1ph}} .
\end{equation}
The one-photon-exchange corrections to the coefficients defined in Sec.~\ref{sec:theory} are $\Delta g\, m = b_1$, $\Delta\gbb = b_2$, and $\Delta\gbbb = b_3$. The corresponding corrections to the field-dependent terms~\eqref{eq:geff} are $\Delta\delta^{(2)}g = b_2\lambda/m$ and $\Delta\delta^{(3)}g = b_3\lambda^2/m$.

The derivatives in Eq.~\eqref{eq:1ph_k} are evaluated numerically, as described in Sec.~\ref{sec:numerical-implementation}. For $k=1$ and $k=2$, the corrections can also be obtained from explicit perturbation-theory formulas. For $k=1$, Eq.~\eqref{eq:1ph_k} reproduces the well-known expression for the one-photon-exchange correction to the $g$ factor of lithium-like ions~\cite{Shabaev:2002:062104}. For $k=2$, the explicit formula is similar to that used for the second-order Zeeman effect in boron-like ions~\cite{Agababaev:17:NIMB,Agababaev:2026:OS}, the nuclear magnetic shielding~\cite{moskovkin:08:os,moskovkin:08:pra}, and both effects in helium-like systems~\cite{Agababaev:2026:PCS}. We use these formulas as an independent check of the numerical differentiation. For $k=3$, the explicit expressions become lengthy, and the numerical differentiation of Eq.~\eqref{eq:1ph_lambda} provides a considerably simpler way to evaluate the correction. This approach was already employed in Ref.~\cite{varentsova:18:pra} for boron-like ions; however, its accuracy was not studied in detail there. Here we analyze it systematically: we relate the limits of the plateau of the finite-difference formulas to the truncation of the perturbative scheme and to the round-off noise, derive their $Z$ dependence, and improve the attainable accuracy by several orders of magnitude. This analysis is of
interest beyond the present problem, since the method can be applied to more complicated corrections, for which explicit formulas are cumbersome.
%
%

\section{Numerical implementation}
\label{sec:numerical-implementation}

As a first step, a finite basis set of solutions of the Dirac equation~\eqref{eq:dirac} without the magnetic field is constructed within the dual-kinetic-balance (DKB) method~\cite{shabaev:04:prl} using B-splines~\cite{Johnson:1988:307, Sapirstein:1996:JPB} of order $k_{\mathrm{sp}}$ (piecewise polynomials of degree $k_{\mathrm{sp}} - 1$) defined on a radial grid of $N_{\mathrm{grid}}$ points; the resulting basis contains $2(N_{\mathrm{grid}} + k_{\mathrm{sp}} - 3)$ functions for each $\kappa$ with $k_{\mathrm{sp}} = 8$. Then, the coefficients $\varepsilon_a^{(k)}$, $\langle n|a^{(k)}\rangle$ and $\varepsilon_c^{(k)}$, $\langle n|c^{(k)}\rangle$ are calculated by the recursion~\eqref{eq:rec_eps}--\eqref{eq:rec_norm} up to third order ($k = 1, 2, 3$) for the valence $2s$, $2p_{1/2}$, and $2p_{3/2}$ states and for the $1s$ core orbitals. With these coefficients, the energies $\weps_a(\lambda)$, $\weps_c(\lambda)$ and the wave functions $\ket{\wa(\lambda)}$, $\ket{\tilde{c}(\lambda)}$ are obtained for arbitrary values of $\lambda$ from Eqs.~\eqref{eq:eps_exp} and~\eqref{eq:psi_exp}.

In contrast to the unperturbed orbitals, whose radial parts and energies do not depend on the projection $m$, the perturbed orbitals and energies are different for different $m$. The calculations are therefore performed separately for each projection: for $m = 1/2$ in the case of the $2s$ and $2p_{1/2}$ states, for $m = 1/2$ and $m = 3/2$ in the case of the $2p_{3/2}$ state, and for both core orbitals with $m = \pm 1/2$. Since $\Vmagn$ breaks the spherical symmetry of the Hamiltonian, the perturbed wave function is no longer an eigenfunction of the total angular momentum $\mathbf{j}^2$. It can, however, be represented as a sum of partial-wave components,
\begin{equation}
\label{eq:pw}
\ket{\wa} = \sum_{\kappa'} \ket{\wa_{\kappa'}} ,
\end{equation}
where $\ket{\wa_{\kappa'}}$ has a definite value of the relativistic angular quantum number $\kappa' = (j' + 1/2)(-1)^{j' + l' + 1/2}$ and the same projection $m$. The operator $\Umag$ couples a state with angular quantum number $\kappa$ only to states with $\kappa' = \kappa$ and $\kappa' = -\kappa \pm 1$. Hence, each order of perturbation theory adds new partial waves: in first order, the components with $\kappa' = -\kappa + 1$ and $\kappa' = -\kappa - 1$ appear, and the second and third orders add further components. In general, the perturbed wave function contains at most 3, 5, and 7 partial waves in first, second, and third order, respectively. The actual number is smaller, since $\kappa' = 0$ does not exist and only components with $j' \ge |m|$ are allowed. Treating the partial-wave components separately allows one to use the standard angular-momentum techniques for the matrix elements. The summations over $k$ and $n$ in Eq.~\eqref{eq:psi_exp} are performed numerically for each component.

With the perturbed energies and wave functions, the one-photon-exchange correction $\Delta\tilde\varepsilon_{\mathrm{1ph}}(\lambda)$ is evaluated from Eq.~\eqref{eq:1ph_lambda} for arbitrary $\lambda$. The expansions~\eqref{eq:eps_exp} and~\eqref{eq:psi_exp} are truncated at a finite order $K$. Since the orbitals and energies entering Eq.~\eqref{eq:1ph_lambda} are then exact up to order $\lambda^K$, the coefficients $b_k$ with $k \le K$ are not affected by the truncation. Therefore, the one-photon-exchange correction to the quadratic Zeeman effect requires the perturbed orbitals and energies up to second order in $\lambda$, and the correction to the cubic effect requires them up to third order.

The two-electron matrix elements are evaluated using the partial-wave expansion of the interaction operator,
\begin{equation}
\label{eq:I_pw}
I(\omega, r_{12})
= \alpha\,(1 - \balpha_1 \cdot \balpha_2)
\sum_{L=0}^{\infty} g_L(\omega, r_1, r_2)\, \frac{4\pi}{2L + 1}
\sum_{M=-L}^{L} Y_{LM}(\hat{\mathbf{r}}_1)\, Y_{LM}^{*}(\hat{\mathbf{r}}_2) ,
\end{equation}
where the explicit formulas for $g_L$ can be found, e.g., in Ref.~\cite{Shabaev:02:pr}. Owing to the angular-momentum selection rules, the summation over $L$ is finite. Each of the four orbitals in a two-electron matrix element is a sum of partial-wave components~\eqref{eq:pw}, so that every matrix element is evaluated as a fourfold sum over the angular quantum numbers of these components. With up to seven components per orbital in third order, this considerably increases the computational cost compared with the field-free case.

The derivatives in Eq.~\eqref{eq:1ph_k} are evaluated numerically with central finite-difference formulas on $s$ symmetric equidistant nodes $\lambda = qh$, where $h$ is the step:
\begin{equation}
\label{fdd}
b_k \approx D_s^{(k)}(h) = h^{-k} \sum_{q=-Q}^{Q} w_q\, \Delta\tilde\varepsilon_{\mathrm{1ph}}(qh),
\end{equation}
where $Q=[s/2]$: for odd $k$ the nodes are $q = \pm 1, \dots, \pm Q$ ($s = 2Q$, $w_0 = 0$), and for even $k$ they are $q = 0, \pm 1, \dots, \pm Q$ ($s = 2Q+1$). Thus the energy is evaluated at $s$ points $\lambda = qh$. The formula is normalized so that $D_s^{(k)} \to b_k$ as $h \to 0$; the $k$th derivative itself equals $k!\, b_k$.

Substituting the Taylor expansion~\eqref{eq:taylor} into Eq.~\eqref{fdd}, we obtain
\begin{equation}
\label{muk}
D_s^{(k)}(h) = \sum_{l} \mu_l b_l h^{l-k},
\end{equation}
where $\mu_l = \sum_{q} w_q q^l$ are the moments of the weights. The weights are determined by the $s$ conditions
\begin{equation}
\mu_l = \sum_{q} w_q q^l = \delta_{lk}, \qquad l = 0, \dots, s-1.
\end{equation}
Then the coefficient of $b_k$ in Eq.~\eqref{muk} equals unity, while the coefficients of all other $b_l$ with $l < s$ vanish.

The symmetry of the nodes provides one additional order of accuracy. For odd $k$ the weights are antisymmetric, $w_{-q} = -w_q$, and all $\mu_l$ with even $l$ vanish; for even $k$ the weights are symmetric, $w_{-q} = w_q$, and all $\mu_l$ with odd $l$ vanish. In both cases the parity of $s$ is opposite to that of $k$, so that $\mu_s = 0$ automatically, and the first nonzero moment after $\mu_k$ is $\mu_{s+1}$. Consequently, the formula is exact for a polynomial of degree $s$, and its error scales as $h^p$, where the order of accuracy is
\begin{equation}
p = s + 1 - k .
\end{equation}
Since the nonzero moments alternate with vanishing ones, the error takes the form
\begin{equation}
D_s^{(k)}(h) - b_k = \mu_{k+p} b_{k+p} h^{p} + \mu_{k+p+2} b_{k+p+2} h^{p+2} + \dots .
\end{equation}
For the odd derivatives ($k = 1, 3$; the linear and cubic Zeeman effects) we use the formulas on $s = 4, 6, 8$ points, and for the second derivative (the quadratic effect), on $s = 5, 7, 9$ points. The corresponding orders of accuracy are $p = 4, 6, 8$ for $k = 1$ and $k = 2$, and $p = 2, 4, 6$ for $k = 3$.
The relative error is
\begin{equation}
r(h) = \frac{D_s^{(k)}(h) - b_k}{b_k} = \mu_{k+p} \frac{b_{k+p}}{b_k} h^p \left[ 1 + O(h^2) \right].
\end{equation}
The condition $|r(h)| = \tau$ yields the right limit of the plateau for a given tolerance $\tau$ on the relative error (the value $\tau = 10^{-6}$ used below serves for illustration and differs from the stability threshold of the automatic procedure described at the end of this section):
\begin{equation}
\label{lamR}
\lambda_R = \left( \frac{\tau}{\left| \mu_{k+p} \right| \left| b_{k+p}/b_k \right|} \right)^{1/p}.
\end{equation}
Here $\lambda_R$ is the value of the step $h$; the largest value of $\lambda$ at which the energy is evaluated is $Q \lambda_R$. The formula is valid as long as $h^2 \ll \left| \mu_{k+p} b_{k+p} / (\mu_{k+p+2} b_{k+p+2}) \right|$, which is verified by checking that the error grows by a factor of $2^p$ when the step is doubled.

The field is treated up to third order within the recursive perturbation theory (Sec.~\ref{sec:theory}), so that the wave function of each orbital has the form $|\tilde a(\lambda)\rangle = |a\rangle + \lambda|a^{(1)}\rangle + \lambda^2|a^{(2)}\rangle + \lambda^3|a^{(3)}\rangle$. The matrix element of the interelectronic interaction is expressed through products of two transition densities (one for each electron line), which are built from products of the large and small components of the orbitals. Since both the valence orbital and the core orbitals are perturbed, at a fixed frequency of the exchanged photon $\Delta\tilde\varepsilon_{\mathrm{1ph}}(\lambda)$ is a polynomial of degree twelve in $\lambda$. Its coefficients $b_1$--$b_3$ coincide with the exact ones, whereas $b_4$ and higher are incomplete: they would require the corrections $|a^{(k)}\rangle$ with $k \ge 4$.

For the $^2P_{1/2}$ state and the $^2P_{3/2}$ state with $|m|= 1/2$, the corrections $|a^{(k)}\rangle$ to the valence orbital contain small denominators $\Delta E_{\mathrm{FS}}^{k}$ due to the mixing of the one-electron states $2p_{1/2}$ and $2p_{3/2}$ with the same $m$, whereas the corrections to the $1s$ core orbitals scale as $(\alpha Z)^{-2k}$. Therefore, the dominant terms are those in which the field enters only through the corrections to the valence orbital: they form a polynomial of degree six with large unphysical coefficients $b_4$--$b_6$. The coefficients $b_7$--$b_{12}$ arise only with the participation of the core corrections and are therefore small: replacing a valence correction by a core correction suppresses the contribution by a factor of $\Delta E_{\mathrm{FS}}/(\alpha Z)^2 \sim (\alpha Z)^2/32$ per power of $\lambda$. In addition, the operator of the interelectronic interaction depends on the field through the photon frequency $\tilde\omega_{ac}$, which turns the polynomial into an infinite series. The contribution of this dependence to $b_1$--$b_3$ is physical, while to the coefficients above the sixth order it adds terms of comparable smallness; the $Z$ dependence of $b_7$ in our data suggests that the tail $b_7$--$b_9$ for the $^2P_{1/2}$ state is in fact dominated by the frequency dependence.

The central-difference formula $D_s^{(k)}$ is exact for a polynomial of degree $s = k+p-1$; therefore, the formulas on 6(7) and 8(9) points eliminate the sixth-degree polynomial exactly, and their error is determined only by the small coefficients $b_7$--$b_{10}$. The error of the 4(5)-point formulas is determined by the coefficients $b_5$ and $b_6$; for the first and second derivatives the right limit of the plateau lies at $\lambda_R \approx 10^{-2}$--$10^{-1}\,\Delta E_{\mathrm{FS}}$ (for $\tau = 10^{-6}$), and for the third derivative on 4 points no plateau with this accuracy arises at all. We emphasize that the wide plateau of the 6--8-point formulas is a property of the scheme truncated at $\lambda^3$: in the two-level model of the $2p_{1/2}$--$2p_{3/2}$ mixing, which treats the field exactly, $b_7/b_5 = -0.47/\Delta E_{\mathrm{FS}}^{2}$, whereas in the calculation $b_7/b_5 \approx 10^{-2}/\Delta E_{\mathrm{FS}}$ (in units of $mc^2$), and the advantage of these formulas would be smaller. This does not affect the values of $b_1$--$b_3$ extracted from the plateau.

For the $^2S_{1/2}$ state and the $^2P_{3/2}$ state with $|m|= 3/2$, there is no close level coupled by the field: the only scale is $(\alpha Z)^2$, and the ratios of coefficients of the same parity behave as $b_l/b_k \propto (\alpha Z)^{-2(l-k)}$. The coefficients $b_4$ and higher are incomplete here as well, but no hierarchy of scales arises, and the advantage of the formulas with more points is due solely to their higher order of accuracy $p$.

To find the dependence of $\lambda_R$ on $Z$, we introduce the dimensionless variable $x = \lambda/E_{\mathrm{sc}}$, where $E_{\mathrm{sc}}$ is the characteristic energy scale (in units of $mc^2$): $E_{\mathrm{sc}} \sim (\alpha Z)^2$ for the $^2S_{1/2}$ state and for the $^2P_{3/2}$ state with $|m|= 3/2$; $E_{\mathrm{sc}} = \Delta E_{\mathrm{FS}} \approx (\alpha Z)^4/32$ (to leading order in $\alpha Z$, neglecting the screening) for the $^2P_{1/2}$ state and for the $^2P_{3/2}$ state with $|m| = 1/2$. Then
\begin{equation}
\Delta\tilde\varepsilon_{\mathrm{1ph}}(\lambda) = E_{\mathrm{sc}} \sum_l \Pi_l x^l = \sum_l \Pi_l E_{\mathrm{sc}}^{1-l} \lambda^l ,
\end{equation}
where $\Pi_l$ are dimensionless amplitudes, so that
\begin{equation}
b_l = \Pi_l E_{\mathrm{sc}}^{1-l}.
\end{equation}
Substituting this into Eq.~\eqref{lamR}, we obtain
\begin{equation}
\lambda_R = \left( \frac{\tau \left| \Pi_k \right| E_{\mathrm{sc}}^{1-k}}{\left| \mu_{k+p} \right| \left| \Pi_{k+p} \right| E_{\mathrm{sc}}^{1-k-p}} \right)^{1/p}
= E_{\mathrm{sc}} \left( \frac{\tau}{\left| \mu_{k+p} \right|} \left| \frac{\Pi_k}{\Pi_{k+p}} \right| \right)^{1/p} \propto Z^{\eta} .
\end{equation}
The amplitudes $\Pi_l$ may be of different origin. For the $^2P_{1/2}$ state, already with an exact treatment of the field, the linear coefficient $b_1$ is determined by a diagonal matrix element and is not related to level mixing, whereas $b_l$ with $l \ge 2$ arise from the mixing with the nearest level. Moreover, as shown above, the coefficients $b_4$ and higher are incomplete in the present scheme, and their amplitudes have a different origin than those of $b_1$--$b_3$. An exact treatment of the field would require corrections to the wave functions of all orders.

Assuming $\Pi_l \propto Z^{\pi_l}$ and $E_{\mathrm{sc}} \propto Z^{s_E}$, we obtain the exponent
\begin{equation}
\eta = s_E + \frac{\pi_k - \pi_{k+p}}{p}.
\end{equation}
Since $\Pi_l$ and $E_{\mathrm{sc}}$ contain corrections in $(\alpha Z)^2$, $\eta$ should be understood as a local exponent, $\eta = d\ln \lambda_R / d\ln Z$.
For the $^2P_{1/2}$ state the correction $(\pi_k - \pi_{k+p})/p$ ranges from $-1/2$ to $+1$, so that $\eta = 3.5$--$5$. For the $^2S_{1/2}$ state and the $^2P_{3/2}$ state with $|m| = 3/2$, the amplitudes of coefficients of the same parity have the same origin, the correction is close to zero, and the right limit scales as $\lambda_R \propto Z^2$ for all formulas used except $D_9^{(2)}$. For the latter, the leading error coefficient $b_{10}$ is additionally suppressed by $(\alpha Z)^2$, since in the nonrelativistic limit the even part of the energy terminates at $\lambda^8$, and $\eta \approx 1.75$.

The left limit of the plateau is set by round-off errors in the double-precision evaluation of the energy. If the values $\Delta\tilde\varepsilon_{\mathrm{1ph}}(qh)$ are computed with independent errors of magnitude $\sigma$ that do not depend on $h$, Eq.~\eqref{fdd} gives the noise of the finite-difference derivative
\begin{equation}
\delta D_s^{(k)} \approx \frac{\sigma \|w\|_2}{h^k}, \qquad \|w\|_2 = \Big( \sum_q w_q^2 \Big)^{1/2}
\end{equation}
(a strict upper bound is obtained by replacing $\|w\|_2$ with $\|w\|_1 = \sum_q |w_q|$). The data confirm this law: for the $^2S_{1/2}$ state at $Z = 18$, when $h$ is decreased by a factor of 32, the scatter of the first, second, and third derivatives in the noise region grows by factors of about $30$, $10^3$, and $5\cdot10^4$ (the expected values are $32$, $32^2 \approx 10^3$, and $32^3 \approx 3\cdot 10^4$). The values of $\sigma$ extracted from the three derivatives agree within an order of magnitude and amount to $10^{-18}$--$10^{-17}$ (in units of $mc^2$), i.e., $10^{-15}$--$10^{-14}$ relative to $\Delta\varepsilon_{\mathrm{1ph}}$ itself, which corresponds to 10--100 machine epsilons in double precision.

\begin{figure}[htbp]
  \centering
  \includegraphics[width=0.9\linewidth]{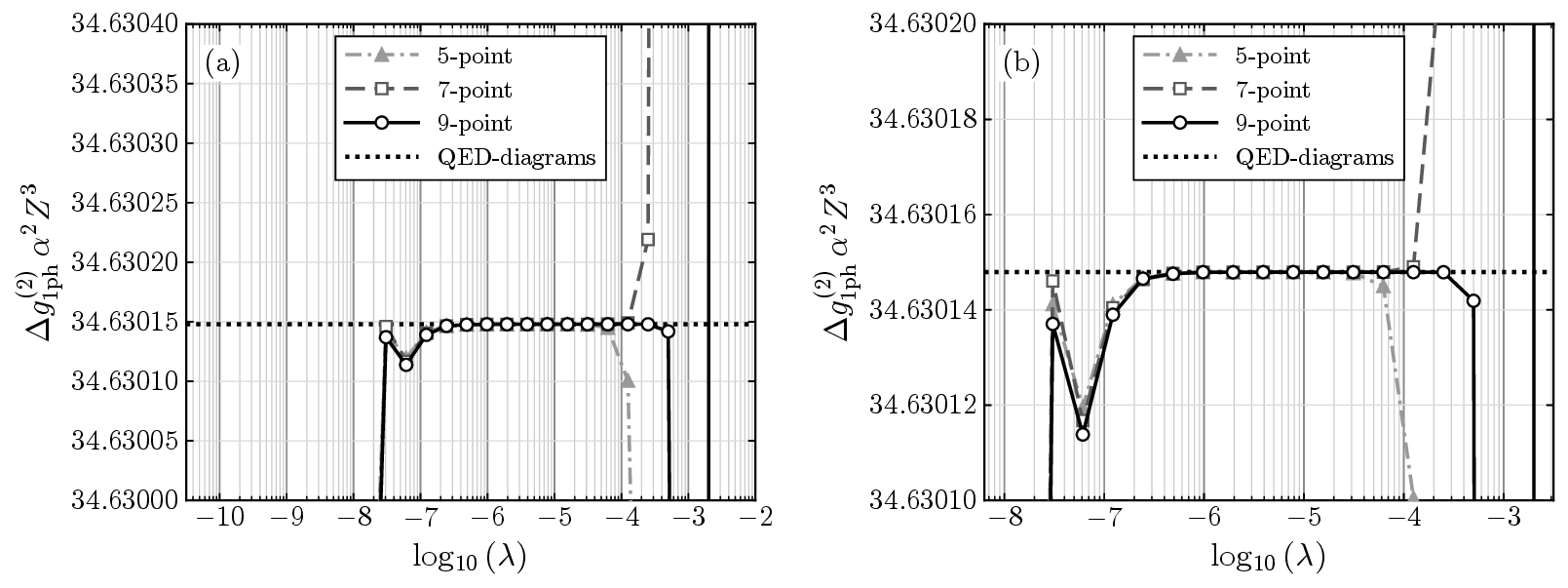}
\caption{One-photon-exchange correction $\dgBBintz$ to the second-order (quadratic)
Zeeman coefficient of the \grstm state of lithium-like oxygen ($Z=8$, Coulomb
potential, $N_{\mathrm{grid}}=100$), scaled as $\dgBBintz\,\alpha^{2}Z^{3}$, as a
function of the step $h$ (in units of $mc^2$). The curves correspond to the central
5-, 7-, and 9-point formulas for the second derivative. The dashed line shows the
value obtained from the explicit perturbation-theory formulas.}
\label{fig:2s_g2_Z8}
\end{figure}

\begin{figure}[htbp]
  \centering
  \includegraphics[width=0.9\linewidth]{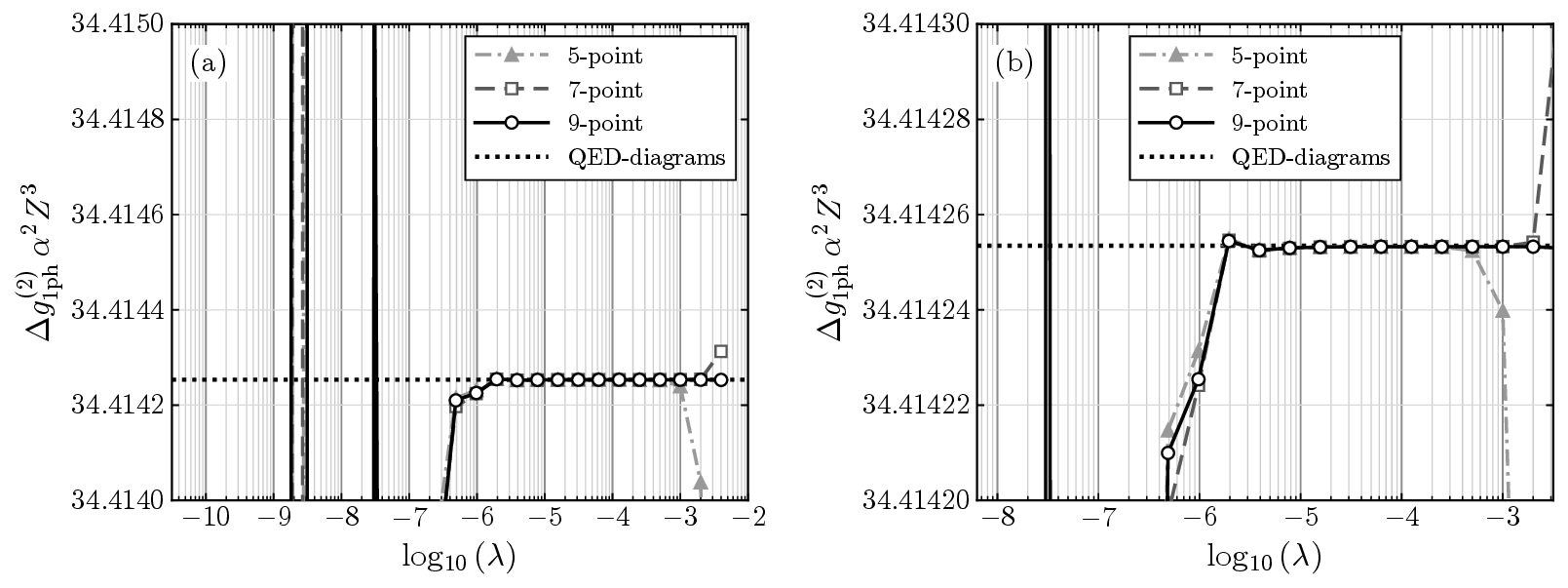}
\caption{Same as Fig.~\ref{fig:2s_g2_Z8}, but for lithium-like germanium ($Z=32$).}
\label{fig:2s_g2_Z32}
\end{figure}

Requiring that the relative noise $\sigma \|w\|_2/(h^k |b_k|)$ does not exceed the tolerance $\tau$, we obtain
\begin{equation}
\label{lamL}
\lambda_L \approx \left( \frac{\sigma \|w\|_2}{\tau |b_k|} \right)^{1/k}.
\end{equation}
The error $\sigma$ grows with $Z$ approximately linearly, together with the energy, whereas the coefficients $b_2$ and $b_3$ decrease rapidly: as $b_2, b_3 \propto (\alpha Z)^{-2}/Z \propto Z^{-3}$ for the $^2S_{1/2}$ state and the $^2P_{3/2}$ state with $|m|= 3/2$, and as $b_2 \propto (\alpha Z)^{-4}/Z \propto Z^{-5}$, $b_3 \propto (\alpha Z)^{-8}/Z \propto Z^{-9}$ for the $^2P_{1/2}$ state and the $^2P_{3/2}$ state with $|m|= 1/2$; at the same time, $b_1 \propto \alpha^2 Z$. Therefore, the left limit behaves as
\begin{equation}
\lambda_L^{(k)} \propto \left( \frac{Z}{|b_k|} \right)^{1/k},
\end{equation}
i.e., $\lambda_L^{(1)} \propto Z^0$, $\lambda_L^{(2)} \propto Z^2$, $\lambda_L^{(3)} \propto Z^{4/3}$ in the first case and $\lambda_L^{(1)} \propto Z^0$, $\lambda_L^{(2)} \propto Z^3$, $\lambda_L^{(3)} \propto Z^{10/3}$ in the second. When going from $Z = 8$ to $Z = 32$, the noise limit for $b_1$ remains practically unchanged; for $b_2$ and $b_3$ of the $^2S_{1/2}$ state it shifts by about one order of magnitude (by factors of 16 and 6 expected, 14 and 6 obtained), and for $b_2$ and $b_3$ of the $^2P_{1/2}$ state, by about two orders of magnitude (by factors of 64 and 100 expected, 67 and 136 obtained). This can be seen by comparing Figs.~\ref{fig:2s_g2_Z8} and~\ref{fig:2s_g2_Z32}, as well as Figs.~\ref{fig:2p_g3_Z8} and~\ref{fig:2p_g3_Z32}.

Equations~\eqref{lamR} and~\eqref{lamL} determine the dependence of the plateau on the nuclear charge. With increasing $Z$, both limits move to larger steps, and the width of the plateau, $\lambda_R/\lambda_L \propto Z^{\eta - \zeta_k}$ with $\lambda_L^{(k)} \propto Z^{\zeta_k}$, depends on the order $k$. It grows with $Z$ for the linear effect ($\eta - \zeta_1 = 2$ for the $^2S_{1/2}$ state and $3.5$--$5$ for the $^2P_{1/2}$ state; for $D_4^{(1)}$ of the $^2P_{1/2}$ state, from about one decade at $Z = 10$ to more than four decades at $Z = 50$). It remains almost constant for the quadratic effect of the $^2S_{1/2}$ state ($\eta - \zeta_2 \approx 0$) and for the cubic effect of the $^2P_{1/2}$ state ($\eta - \zeta_3 \approx 0.2$--$0.3$), and grows moderately in the remaining cases.

In the actual calculations, the step is varied from $6\cdot10^{-11}$ to $4\cdot10^{-3}$ and is doubled at each step, $h_{i+1} = 2h_i$. The plateau is located automatically for each $Z$, state, order $k$, formula $D_s^{(k)}$, and grid size $N_{\mathrm{grid}}$. Starting from the smallest step, the algorithm finds the first four consecutive points whose relative deviation from their mean does not exceed $10^{-5}$ and extends this sequence to larger steps as long as the added points satisfy the same condition. The threshold is then decreased stepwise down to $10^{-8}$ by discarding points at the ends of the plateau, as long as at least four points remain. The requirement of at least four points excludes spurious plateaus near the turning point, where the truncation error and the round-off noise are of comparable size and two or three neighboring values may agree accidentally. With the Coulomb potential, the threshold reaches $10^{-8}$; with the screening potentials, the scatter of the values on the plateau is about $10^{-6}$, and the threshold remains at the level of $10^{-5}$. The threshold serves only as a criterion for accepting points into the plateau; points with large deviations are excluded. The uncertainty is then evaluated from the accepted points, Eq.~\eqref{bunc}, and can be considerably smaller than the threshold. The plateaus obtained with $N_{\mathrm{grid}} = 100$ and $120$ (in some cases also $N_{\mathrm{grid}} = 80$) are combined into a single set of $N$ points $D_i$, and the final value of $b_k$ is their mean,
\begin{equation}
\label{bmean}
\bar b_k = \frac{1}{N} \sum_{i=1}^{N} D_i .
\end{equation}
The uncertainty of the numerical differentiation is estimated as the root-mean-square deviation
\begin{equation}
\label{bunc}
\delta b_k = \left[ \frac{1}{N} \sum_{i=1}^{N} \left( D_i - \bar b_k \right)^2 \right]^{1/2}.
\end{equation}
This estimate includes the residual truncation error at the right end of the plateau, the round-off noise at its left end, and the dependence on the grid size. Since the grids with the steps $h$ and $2h$ share part of their nodes, the values on the plateau are not statistically independent, and $\delta b_k$ is not divided by $\sqrt{N}$.

\begin{figure}[htbp]
  \centering
  \includegraphics[width=0.9\linewidth]{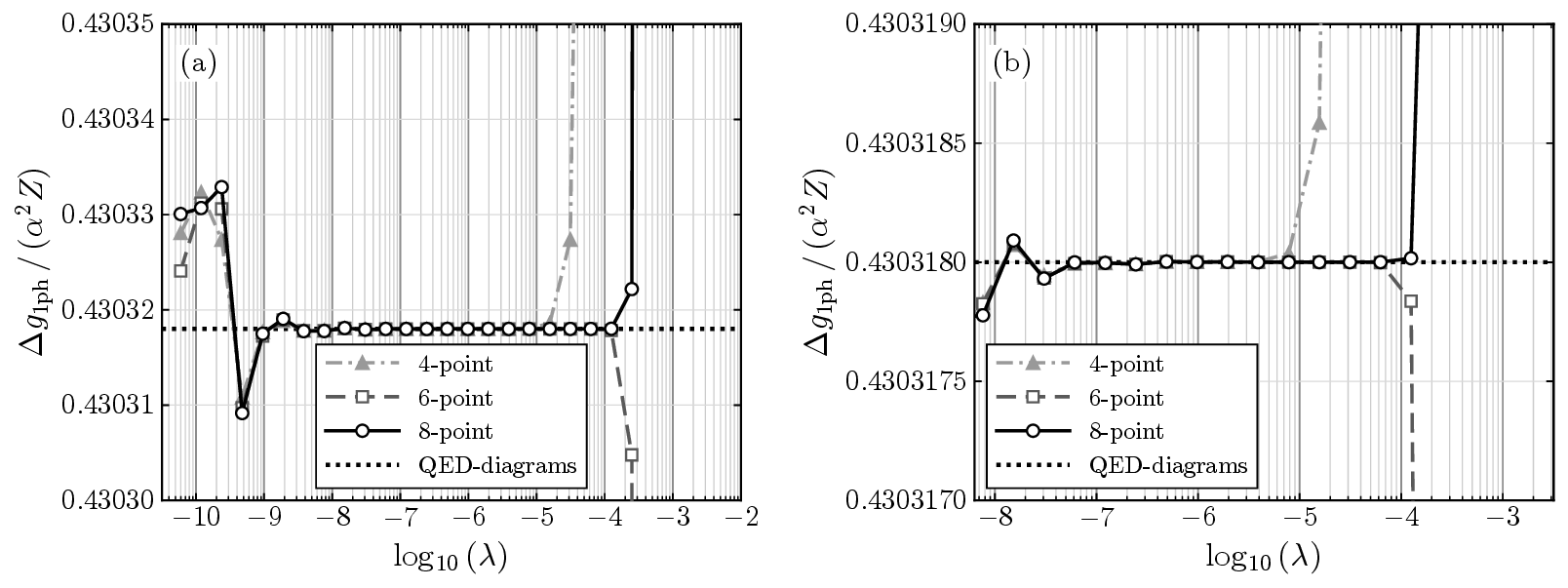}
\caption{One-photon-exchange correction $\dgintz$ to the $g$ factor of the \grstm state
of lithium-like oxygen ($Z=8$, Coulomb potential, $N_{\mathrm{grid}}=100$), obtained by
numerical differentiation of $\Delta\tilde\varepsilon_{\mathrm{1ph}}(\lambda)$,
Eq.~\eqref{fdd}, as a function of the step $h$ (in units of $mc^2$). The curves
correspond to the central 4-, 6-, and 8-point formulas for the first derivative.
The dashed line shows the value obtained from the explicit perturbation-theory
formulas.}
\label{fig:2s_g1_Z8}
\end{figure}

\begin{figure}[htbp]
  \centering
  \includegraphics[width=0.9\linewidth]{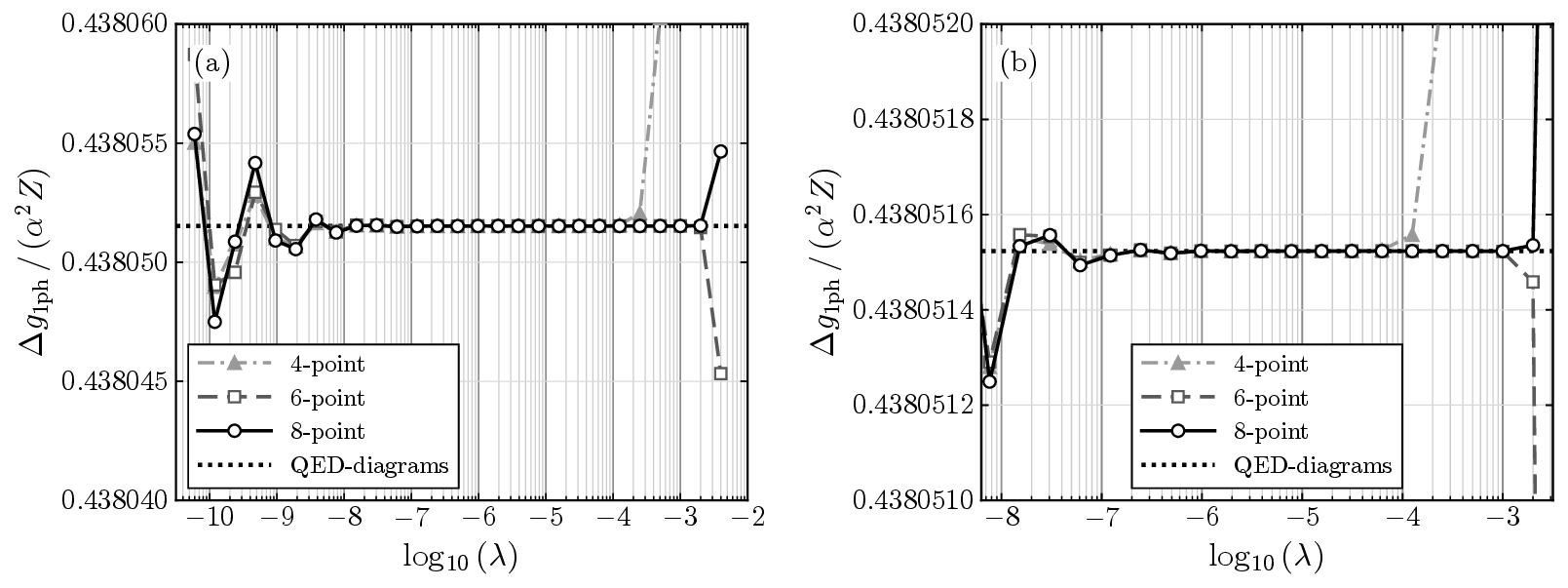}
\caption{Same as Fig.~\ref{fig:2s_g1_Z8}, but for lithium-like germanium ($Z=32$).}
\label{fig:2s_g1_Z32}
\end{figure}

\begin{figure}[htbp]
  \centering
  \includegraphics[width=0.9\linewidth]{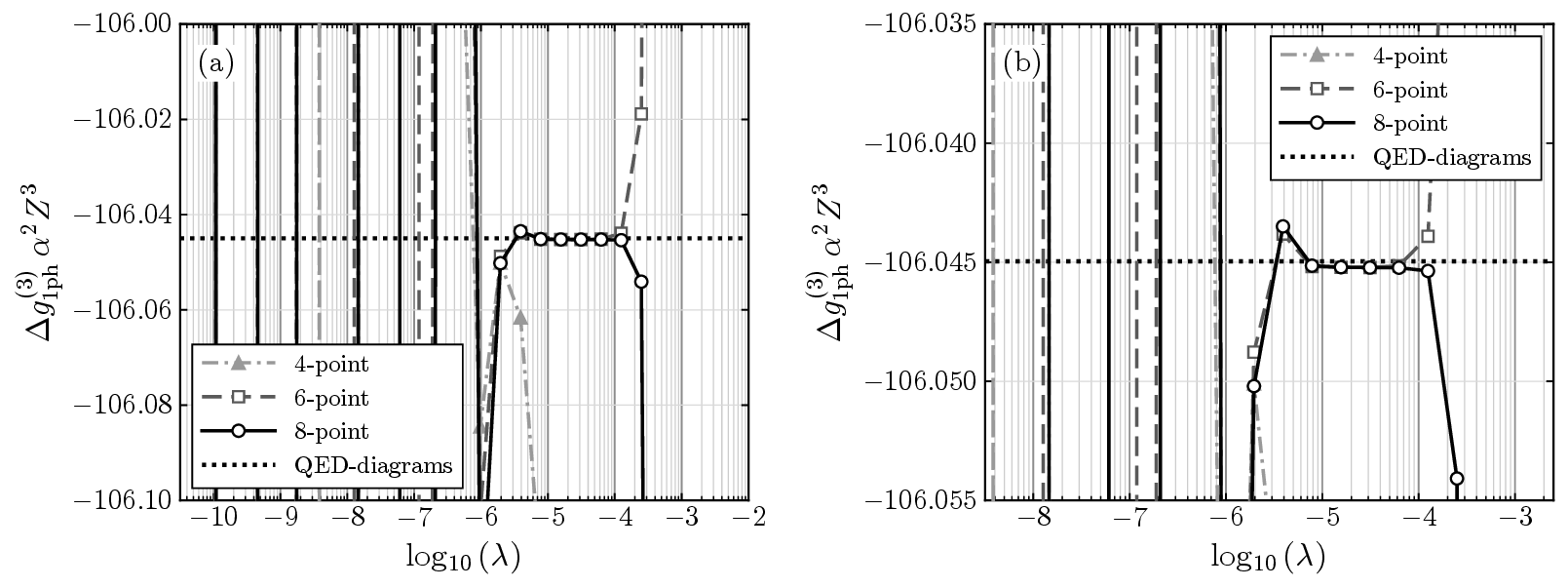}
\caption{One-photon-exchange correction $\dgBBBintz$ to the third-order (cubic) Zeeman coefficient of the \grstm state of lithium-like oxygen ($Z=8$, Coulomb potential, $N_{\mathrm{grid}}=100$), scaled as $\dgBBBintz\,\alpha^{2}Z^{3}$, as a function of the step $h$ (in units of $mc^2$). The curves correspond to the central
4-, 6-, and 8-point formulas for the third derivative. No explicit perturbation-theory formulas are available for this correction; its value is determined from the plateau of the 6- and 8-point formulas, whereas the 4-point formula ($p = 2$) does not reach the required accuracy. The dashed line shows the value obtained by an independent calculation based on a different approach (see Sec.~\ref{sec:numerical-implementation}).}
\label{fig:2s_g3_Z8}
\end{figure}

\begin{figure}[htbp]
  \centering
  \includegraphics[width=0.9\linewidth]{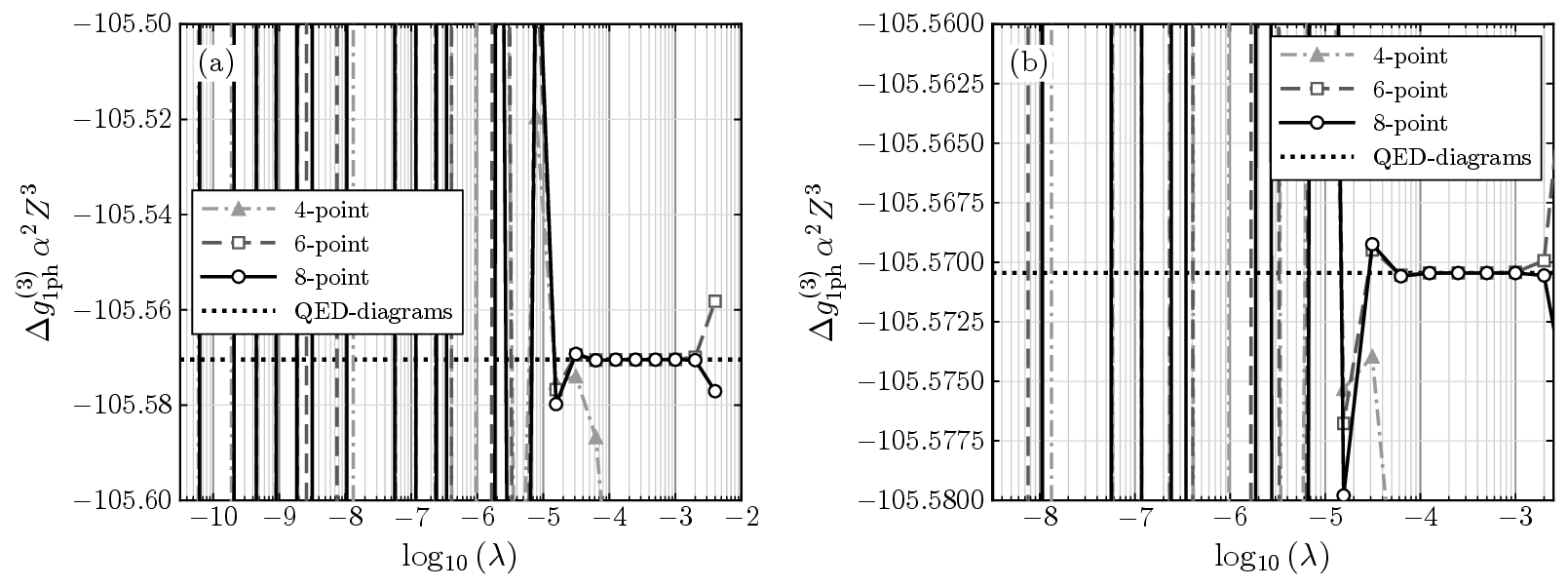}
\caption{Same as Fig.~\ref{fig:2s_g3_Z8}, but for lithium-like germanium ($Z=32$).}
\label{fig:2s_g3_Z32}
\end{figure}

\begin{figure}[htbp]
  \centering
  \includegraphics[width=0.9\linewidth]{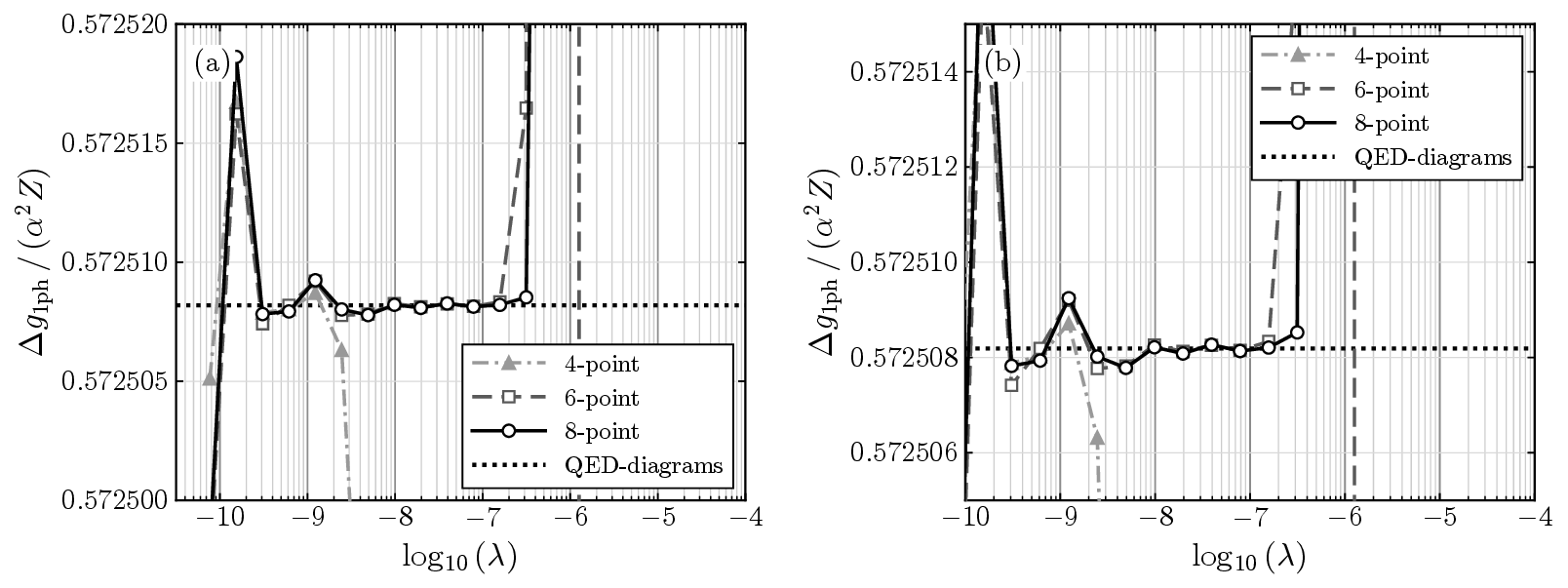}
\caption{Same as Fig.~\ref{fig:2s_g1_Z8}, but for the \exstm state.}
\label{fig:2p_g1_Z8}
\end{figure}

\begin{figure}[htbp]
  \centering
  \includegraphics[width=0.9\linewidth]{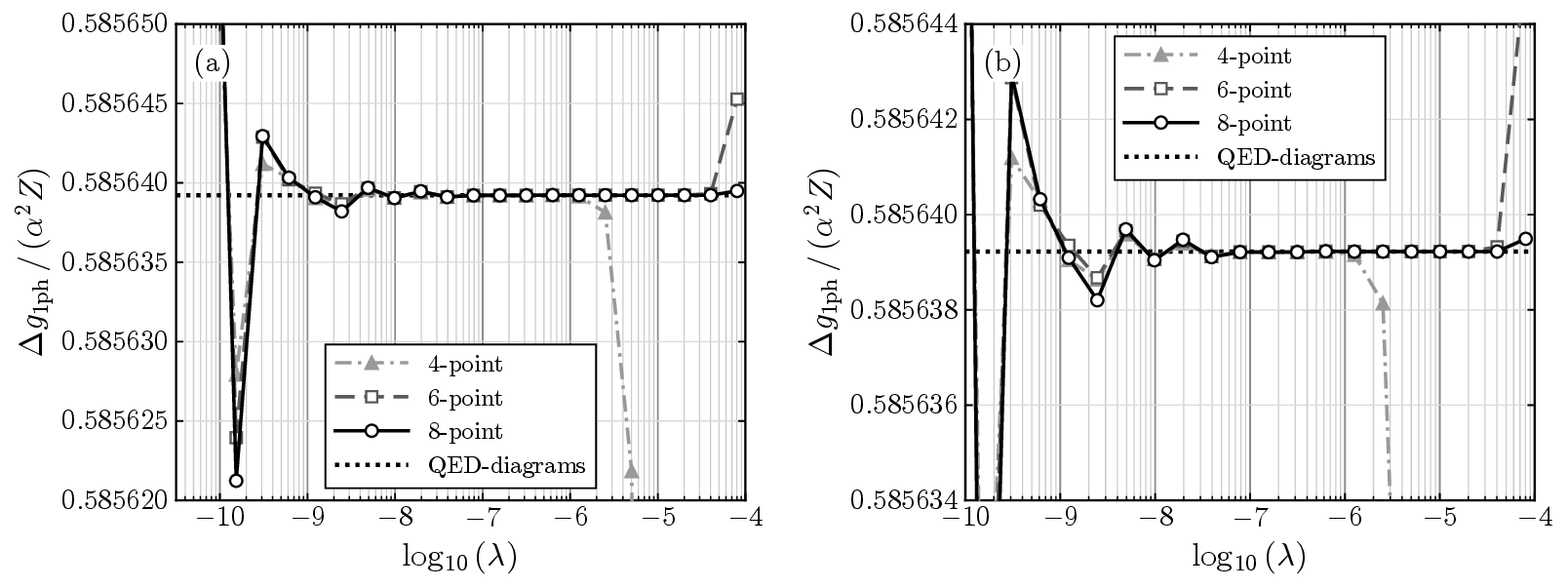}
\caption{Same as Fig.~\ref{fig:2p_g1_Z8}, but for lithium-like germanium ($Z=32$).}
\label{fig:2p_g1_Z32}
\end{figure}

\begin{figure}[htbp]
  \centering
  \includegraphics[width=0.9\linewidth]{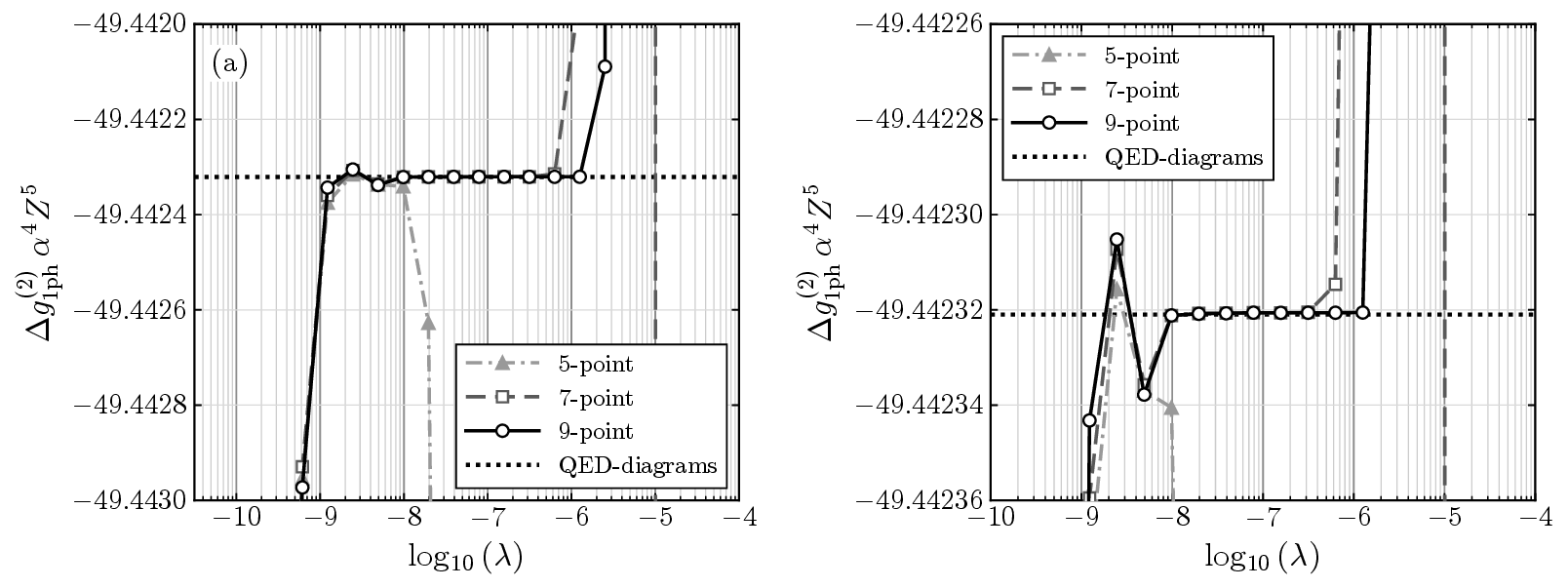}
\caption{Same as Fig.~\ref{fig:2s_g2_Z8}, but for the \exstm state; the correction
is scaled as $\dgBBintz\,\alpha^{4}Z^{5}$.}
\label{fig:2p_g2_Z8}
\end{figure}

\begin{figure}[htbp]
  \centering
  \includegraphics[width=0.9\linewidth]{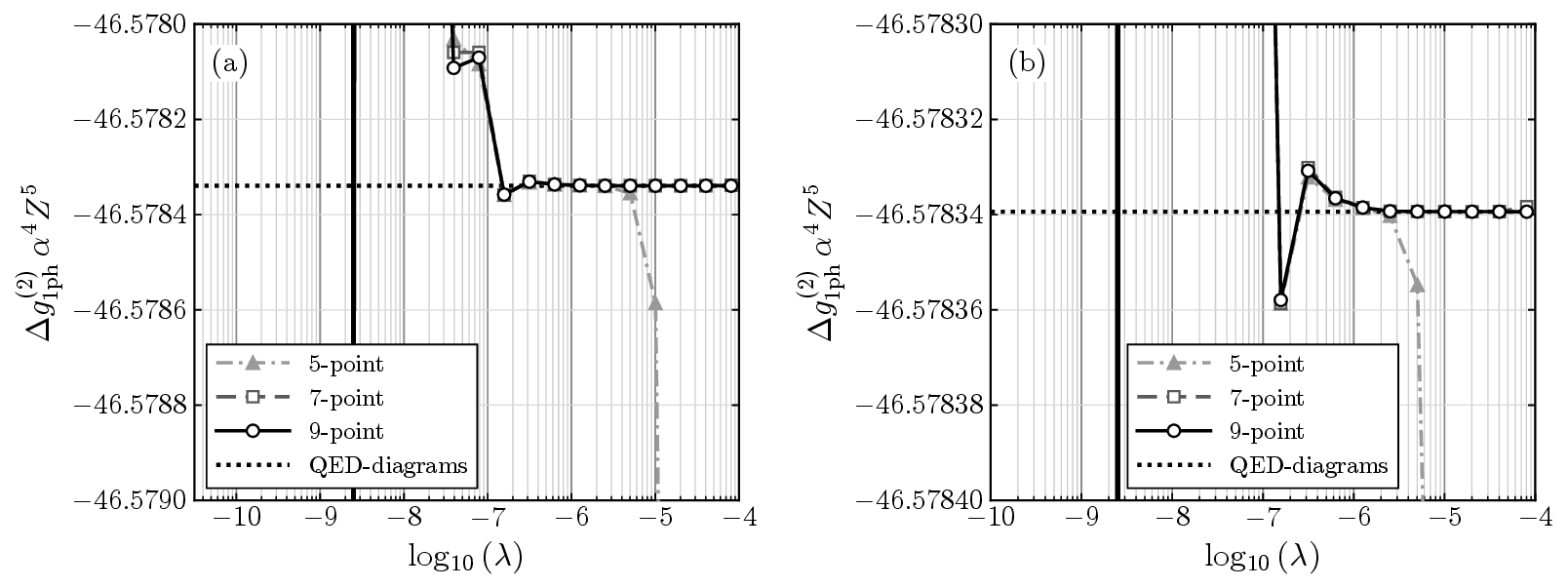}
\caption{Same as Fig.~\ref{fig:2p_g2_Z8}, but for lithium-like germanium ($Z=32$).}
\label{fig:2p_g2_Z32}
\end{figure}

\begin{figure}[htbp]
  \centering
  \includegraphics[width=0.9\linewidth]{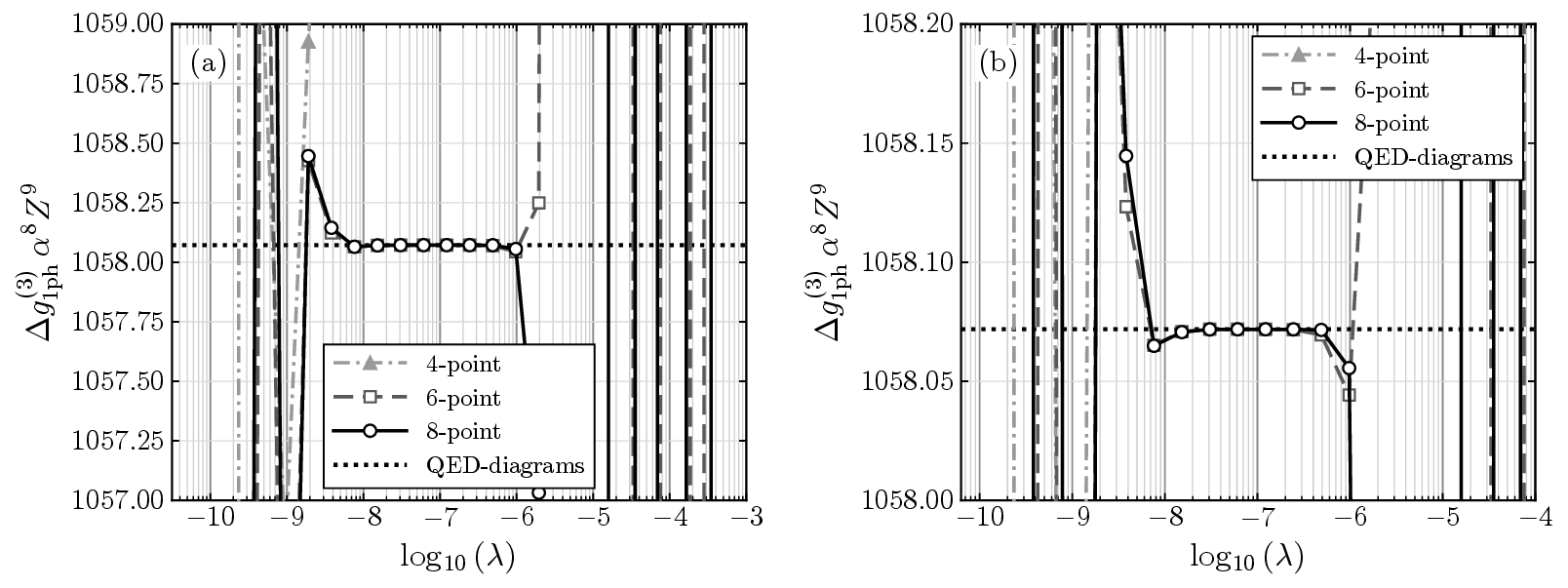}
\caption{Same as Fig.~\ref{fig:2s_g3_Z8}, but for the \exstm state; the correction
is scaled as $\dgBBBintz\,\alpha^{8}Z^{9}$.}
\label{fig:2p_g3_Z8}
\end{figure}

\begin{figure}[htbp]
  \centering
  \includegraphics[width=0.9\linewidth]{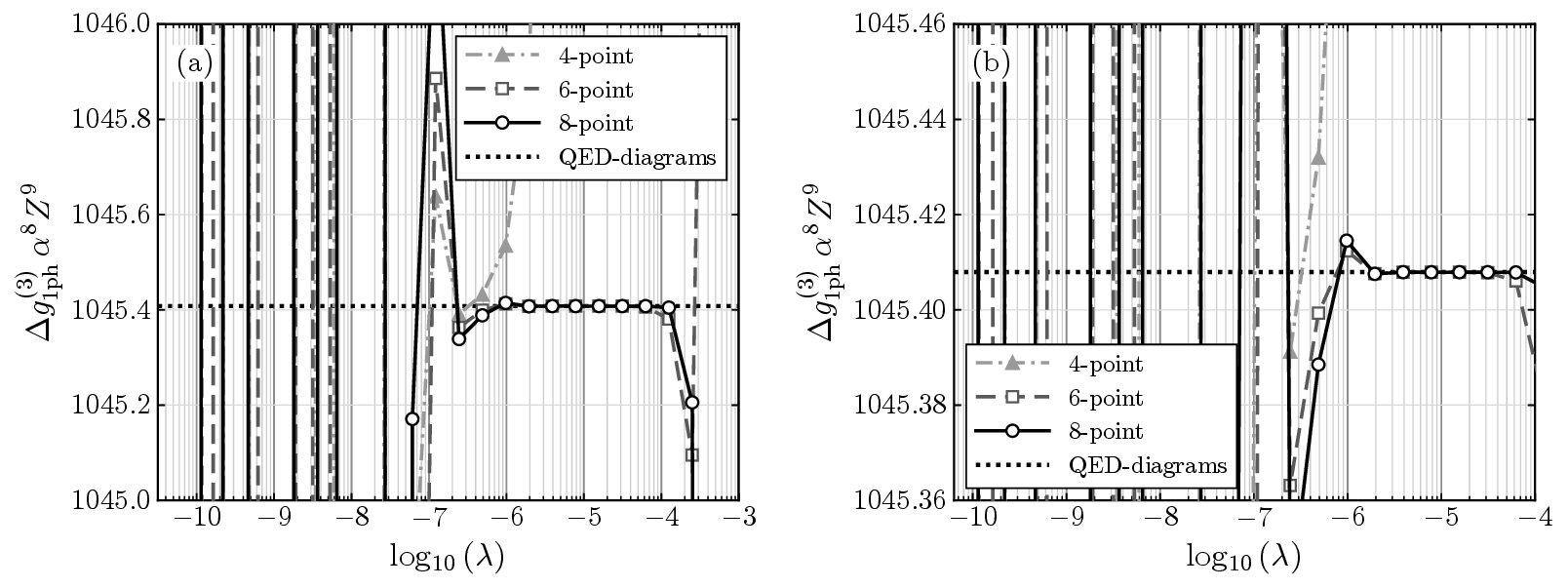}
\caption{Same as Fig.~\ref{fig:2p_g3_Z8}, but for lithium-like germanium ($Z=32$).}
\label{fig:2p_g3_Z32}
\end{figure}

\begin{figure}[htbp]
  \centering
  \includegraphics[width=0.9\linewidth]{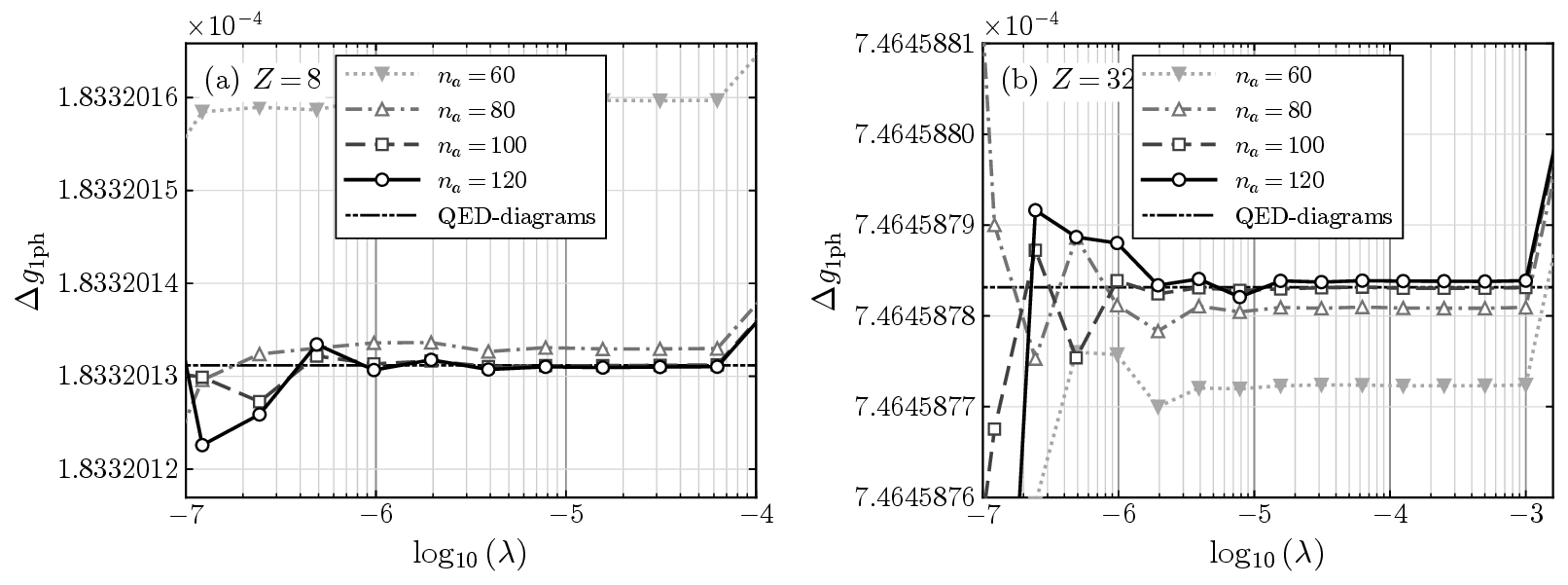}
\caption{Convergence of the one-photon-exchange correction to the $g$ factor of the
$^2S_{1/2}$ state with respect to the B-spline parameter $N_{\rm grid}$: the
eight-point finite-difference derivative $D_8^{(1)}(h)$ as a function of the
step $h$ for $N_{\rm grid} = 60$, 80, 100, and 120 [$2(N_{\rm grid}+k_{\rm sp} - 3)$ basis functions, $k_{\rm sp} = 8$],
Coulomb potential; (a) $Z = 8$, (b) $Z = 32$. The values are shown without
factoring out the $\alpha Z$ dependence, so the vertical scales of the panels
differ. The dashed line shows the value obtained from the explicit perturbation-theory formulas.}
\label{fig:basis}
\end{figure}

The dependence of $D_s^{(k)}(h)$ on the step for $k = 1, 2, 3$ is shown in
Figs.~\ref{fig:2s_g1_Z8}--\ref{fig:2s_g3_Z32} for the $^2S_{1/2}$ state and in
Figs.~\ref{fig:2p_g1_Z8}--\ref{fig:2p_g3_Z32} for the $^2P_{1/2}$ state, for
$Z = 8$ and $Z = 32$, the Coulomb potential, and $N_{\rm grid} = 100$. The parameter $N_{\mathrm{grid}}$
of the B-spline basis sets both the knot sequence and the number of basis functions, $2(N_{\mathrm{grid}} + k_{\mathrm{sp}} - 3)$, where $k_{\mathrm{sp}}$ is the order of the B-splines ($k_{\mathrm{sp}} = 8$ in our calculations). Therefore, the convergence with respect to the knot
sequence and to the basis size cannot be separated and is studied by varying $N_{\mathrm{grid}}$
alone. Figure~\ref{fig:basis} shows $D_8^{(1)}(h)$ for the $g$ factor of the
$^2S_{1/2}$ state for $N_{\mathrm{grid}} = 60$, 80, 100, and 120. The shape of the curves does
not depend on $N_{\mathrm{grid}}$: the right edge of the plateau is set by the truncation error
of the finite-difference formula and the left edge by the round-off noise, both
of which are governed by the step rather than by the basis. Only the plateau value depends on $N_{\mathrm{grid}}$, and it converges monotonically as $N_{\mathrm{grid}}$
increases. At $Z = 32$, the relative deviation from the result obtained with
$N_{\mathrm{grid}} = 120$ is $1.5\cdot10^{-8}$, $4\cdot10^{-9}$, and $1\cdot10^{-9}$ for
$N_{\mathrm{grid}} = 60$, 80, and 100, respectively; at $Z = 8$, it is $1.6\cdot10^{-7}$,
$1\cdot10^{-8}$, and $1\cdot10^{-9}$. Each increase of $N_{\mathrm{grid}}$ by 20 reduces this
deviation by a factor of 3--4 at $Z = 32$ and by about an order of magnitude at
$Z = 8$. Thus, for $N_{\mathrm{grid}} = 100$ the error due to the basis incompleteness is about
$10^{-9}$, which is smaller than the deviations from the reference values given below.

For the $g$ factor and the quadratic effect, the corrections were also calculated independently from the explicit perturbation-theory formulas 
; these reference values are indicated in the
figures. With the Coulomb potential, the relative deviation of the finite-difference results from the reference values is $4\cdot10^{-9}$--$2\cdot10^{-8}$ for both $b_1$ and $b_2$. With the screening potentials, it is $2\cdot10^{-7}$--$10^{-6}$ for $b_1$ and $10^{-8}$--$6\cdot10^{-8}$ for $b_2$, in accordance with the larger scatter of the values on the plateau.

For the cubic effect, no explicit formulas are available. As an independent check, the one-photon-exchange correction $b_3$ was also computed for $Z = 8$ and $32$ with the Coulomb potential by a different approach, developed by one of the authors and based on an automated evaluation of the corresponding diagrams. The two results agree within $10^{-6}$ in relative units for all states, in accordance with the uncertainty $\delta b_3$ estimated from the plateau, Eq.~\eqref{bunc}. We note that the numerical uncertainty of the present approach is several orders of magnitude smaller than the spread of the results with respect to the screening potential and the expected size of the QED corrections, so that it is sufficient for the present purposes. The advantage of the numerical differentiation is its generality: it requires only the
field-dressed orbitals and energies and the same procedure applies to any diagram, without derivation of explicit formulas for a given order in the field.



%


%

%

\section{Results and discussion}
\label{sec:results}

We have calculated the leading contributions and the one-photon-exchange corrections to the quadratic and cubic Zeeman effects for the $^2S_{1/2}$, $^2P_{1/2}$, and $^2P_{3/2}$ states of lithium-like ions in the range $Z = 6$--$92$; the linear term, obtained in the same calculations, serves as a test. In order to partly account for the higher-order interelectronic-interaction effects and to estimate the corresponding uncertainty, we use four screening potentials: the core-Hartree (CH) potential and three potentials of the $x_\alpha$ family, namely, the Dirac--Hartree (DH), Kohn--Sham (KS), and Dirac--Slater (DS) potentials, which correspond to $x_\alpha = 0$, $2/3$, and $1$, respectively~\cite{Glazov:2006:330, Sapirstein:2002:042501}. The KS, DS, and DH potentials include the Latter correction. The results obtained with the Coulomb potential of the nucleus are also presented. The \ZeemanReference{} potential is used as the reference one, since its exchange term, with $x_\alpha = 2/3$, is obtained by Kohn and Sham from the variation of the exact exchange energy of the homogeneous electron gas~\cite{Kohn:1965}, whereas the Dirac--Slater value $x_\alpha = 1$ results from averaging the exchange potential over the occupied states. Since the calculations are performed to all orders in $\alpha Z$ with the complete Dirac spectrum, they include the contribution of the negative-energy states, which gives the diamagnetic part of $\gbb$ and is therefore essential for the quadratic Zeeman effect.

The leading-order terms are obtained as spectral sums over the complete Dirac spectrum by the recursion~\eqref{eq:rec_eps}--\eqref{eq:rec_norm} and contain no finite-difference error. The numerical uncertainty of the one-photon-exchange corrections, estimated from the plateau as described in Sec.~\ref{sec:numerical-implementation}, ranges from $10^{-9}$ to $\cdot10^{-6}$ in relative units. For the potentials with the Latter correction, an additional uncertainty arises from the convergence with respect to $N_{\rm grid}$, which is caused by the inaccuracy of the Latter radius; it does not exceed $10^{-6}$ so that the total numerical uncertainty does not exceed $2\cdot10^{-6}$. These uncertainties are negligible compared with the spread of the results obtained with different screening potentials, so that the uncertainty of the total values is determined by the uncalculated higher-order interelectronic-interaction effects. The one-photon-exchange correction to the $g$ factor agrees to all digits given there with the results of Ref.~\cite{Shabaev:2002:062104} for the $2s$ state and of Ref.~\cite{zinenko:25} for the $2p_j$ states.

\subsection{Quadratic Zeeman effect}
\label{sec:quadratic}

The second-order coefficient including the interelectronic-interaction correction is written as
\begin{equation}
\label{eq:g2_total}
\gbb = \gbb_{0} + \dgBBintz + \dots ,
\end{equation}
where $\gbb_{0}$ is the leading-order contribution, calculated with the screening potential by the recursion~\eqref{eq:rec_eps}--\eqref{eq:rec_norm}, and $\dgBBintz = b_2$ is the one-photon-exchange correction~\eqref{eq:1ph_k}, obtained by numerical differentiation as described in Sec.~\ref{sec:numerical-implementation}. The values of $\dgBBintz$ agree with those obtained from the explicit perturbation-theory formulas within the accuracy given in Sec.~\ref{sec:numerical-implementation}.

As a test of the leading-order terms, we compare the results obtained with the Coulomb potential with the nonrelativistic limit. The $2s$ state and the $2p_{3/2}$ state with $|m| = 3/2$ (i.e., $m_l = 1$, $m_s = 1/2$) are eigenstates of $L_z$ and $S_z$. Since $L_z + 2S_z$ commutes with the nonrelativistic Hamiltonian, it has no nondiagonal matrix elements between these states and any other states, and the second-order shift reduces to the diamagnetic term $\langle r_\perp^2 \rangle /2$, where $r_\perp^2 = x^2 + y^2$ and $r$ is measured in units of $\hbar/(mc)$. This yields, in agreement with Ref.~\cite{Agababaev:2026:EOS}, 
\begin{equation}
\label{eq:nr_dia}
\gbb_{0}(2s) = \frac{14}{(\alpha Z)^2} , \qquad
\gbb_{0}(2p_{3/2}, |m| = 3/2) = \frac{12}{(\alpha Z)^2} .
\end{equation}
For the $2p_{1/2}$ and $2p_{3/2}$ states with $|m| = 1/2$, the leading contribution comes from the magnetic mixing of the fine-structure partners. The nondiagonal matrix element of $L_z + 2S_z$ between them equals $\sqrt{2}/3$, and their splitting is $\Delta E_{\mathrm{FS}} = (\alpha Z)^4/32$, which yields
\begin{equation}
\label{eq:nr_fs}
\gbb_{0} = \mp \frac{2}{9\,\Delta E_{\mathrm{FS}}} = \mp \frac{64}{9\,(\alpha Z)^4} , \qquad
\gbbb_{0} = \pm \frac{2}{27\,\Delta E_{\mathrm{FS}}^2} = \pm \frac{2048}{27\,(\alpha Z)^8} ,
\end{equation}
where the upper (lower) sign corresponds to the $2p_{1/2}$ ($2p_{3/2}$) state with $m = 1/2$, and the diamagnetic contribution, suppressed by the factor $(\alpha Z)^2$, is omitted. At $Z = 6$, our Coulomb results give $\gbb_{0}(\alpha Z)^2 = 13.98$ for the $2s$ state and $11.99$ for the $2p_{3/2}$, $|m| = 3/2$ state, $\gbb_{0}(\alpha Z)^4 = -7.08$ and $+7.12$, and $\gbbb_{0}(\alpha Z)^8 = 75.82$ and $-75.82$ for the $2p_{1/2}$ and $2p_{3/2}$, $m = 1/2$ states, respectively, in agreement with Eqs.~\eqref{eq:nr_dia} and~\eqref{eq:nr_fs} within {0.5\%}; the deviation is of relative order $(\alpha Z)^2$.

The results for the $^2S_{1/2}$ and $^2P_{1/2}$ states are given in Tables~\ref{tab:quad_2S1} and~\ref{tab:quad_2P1}, and those for the $^2P_{3/2}$ state with $|m| = 1/2$ and $|m| = 3/2$ in Tables~\ref{tab:quad_2P3_1} and~\ref{tab:quad_2P3_3}. Since $\gbb(-m) = \gbb(m)$, the values are given for positive $m$. For the Coulomb potential and each of the four screening potentials, the tables list $\gbb_{0}$, $\dgBBintz$, and their sum.

The sign of $\gbb$ reflects its origin. For the $^2P_{1/2}$ and $^2P_{3/2}$ states with $|m| = 1/2$, the dominant contribution comes from the magnetic mixing of the fine-structure partners, which pushes the levels apart: $\gbb < 0$ for $^2P_{1/2}$ and $\gbb > 0$ for $^2P_{3/2}$, with $|\gbb| \propto \Delta E_{\mathrm{FS}}^{-1}$. For the $^2S_{1/2}$ state and the $^2P_{3/2}$ state with $|m| = 3/2$, such a partner is absent, and the positive diamagnetic contribution of the negative-energy states dominates, so that $\gbb \propto (\alpha Z)^{-2}$.

The spread of the results with respect to the screening potential, defined as the difference between the largest and smallest values obtained with the four screening potentials (\ZeemanScreening; the Coulomb potential is not included) divided by the absolute value of their mean, serves as an estimate of the uncalculated higher-order interelectronic-interaction contributions. This spread is significantly smaller for the sum $\gbb_{0} + \dgBBintz$ than for $\gbb_{0}$ alone: it is reduced by a factor of 4--7 at $Z = 6$ and by a factor of 65--240 at $Z = 92$. The remaining relative spread of the total value ranges from 2--4\% at $Z = 6$ to below $5\times10^{-4}$ at $Z = 92$. Thus, the one-photon-exchange correction accounts for the dominant part of the interelectronic-interaction effect.

\subsection{Cubic Zeeman effect}
\label{sec:cubic}

By analogy with the second order, the third-order coefficient is written as
\begin{equation}
\label{eq:g3_total}
\gbbb = \gbbb_{0} + \dgBBBintz + \dots ,
\end{equation}
where the leading term $\gbbb_{0}$ is evaluated within the recursive scheme and the one-photon-exchange correction $\dgBBBintz = b_3$ is obtained by numerical differentiation with the perturbed orbitals and energies taken up to third order in $\lambda$.

The results for the $^2S_{1/2}$ and $^2P_{1/2}$ states and for the $^2P_{3/2}$ state with $|m| = 1/2$ and $|m| = 3/2$ are presented in Tables~\ref{tab:cub_2S1}--\ref{tab:cub_2P3_3} for positive $m$; the values for negative $m$ follow from the symmetry relation $\gbbb(-m) = -\gbbb(m)$. For the states without a fine-structure partner with the same projection, the $2s$ state and the $2p_{3/2}$ state with $|m| = 3/2$, the cubic term vanishes in the nonrelativistic limit. Indeed, in this limit the operator $L_z + 2S_z$ commutes both with the unperturbed Hamiltonian and with the diamagnetic term $\lambda^2 r_\perp^2/2$, and these states are its eigenstates. Therefore, the nonrelativistic energy contains only the linear term and even powers of $\lambda$. The cubic coefficient is thus of relativistic origin: it is suppressed by the factor $(\alpha Z)^2$ relative to the characteristic scale $E_{\mathrm{sc}}^{-2} \sim (\alpha Z)^{-4}$ of these states and scales as $(\alpha Z)^{-2}$, i.e., in the same way as the diamagnetic quadratic coefficient, whereas for the states with a fine-structure partner $\gbbb \propto \Delta E_{\mathrm{FS}}^{-2} \propto (\alpha Z)^{-8}$. For example, with the Coulomb potential, $\gbbb_{0}(\alpha Z)^2 = -39.2$ for the $2s$ state at $Z = 6$, and this value changes by less than 2\% up to $Z = 20$ and by 4\% up to $Z = 32$.

As in the second order, the spread of the results obtained with different screening potentials is smaller for $\gbbb_{0} + \dgBBBintz$ than for $\gbbb_{0}$ for all states, so that the dominant part of the interelectronic-interaction effect is taken into account. The reduction is weakest at low $Z$ for the $^2P_{3/2}$ state with $|m| = 3/2$ (a factor of 1.7 at $Z = 6$); however, the spread of $\gbbb_{0}$ is already small for this state, and the remaining relative spread is 1.4\%. The largest remaining spread at $Z = 6$, about 17\%, is found for the $^2P_{1/2}$ and $^2P_{3/2}$ states with $|m| = 1/2$, where the spread is reduced by a factor of 3.3. At $Z = 92$, the reduction reaches a factor of 35--90.

\subsection{Field-dependent corrections to the $g$ factor}
\label{sec:delta_g}

The quadratic and cubic coefficients determine the field-dependent corrections $\delta^{(2)}g$ and $\delta^{(3)}g$ to the $g$ factor, Eq.~\eqref{eq:geff}. Only the cubic term contributes to the splitting of the sublevels $\pm m$ (Sec.~\ref{sec:theory}) and thus enters directly the $g$ factor measured in Penning traps. In Tables~\ref{tab:dg_quad} and~\ref{tab:dg_cub}, we present $\delta^{(2)}g$ and $\delta^{(3)}g$ at $B = 1$~T, obtained with the \ZeemanReference{} potential; the uncertainty is the half-spread of the results obtained with the four screening potentials. For a field of $B$~T, the tabulated values of $\delta^{(2)}g$ and $\delta^{(3)}g$ should be multiplied by $B$ and $B^2$, respectively.  The QED corrections, which are beyond the scope of the present work, are expected to be of relative order $\alpha/\pi \approx 2\times10^{-3}$ (cf. Ref.~\cite{Agababaev:2025:PRA}). At high $Z$, this exceeds the spread of the results obtained with different screening potentials; therefore, the uncertainties given in Tables~\ref{tab:dg_quad} 
 and~\ref{tab:dg_cub} account for the uncalculated 
interelectronic-interaction effects only.

For the $^2P_{3/2}$ substates with $|m| = 3/2$, there is no fine-structure partner with the same projection, so the nonlinear coefficients are not enhanced by the factor $\Delta E_{\mathrm{FS}}^{-1}$. In the nonrelativistic limit with the Coulomb potential, Eqs.~\eqref{eq:nr_dia} and~\eqref{eq:nr_fs} give
\begin{equation}
\label{eq:supp}
\frac{\gbb(|m| = 3/2)}{\gbb(|m| = 1/2)} = \frac{54\,\Delta E_{\mathrm{FS}}}{(\alpha Z)^2} = \frac{27}{16}\,(\alpha Z)^2 .
\end{equation}
Our Coulomb results for $\gbb_{0}$ give $3.230\times10^{-3}$ at $Z = 6$, in agreement with Eq.~\eqref{eq:supp} ($3.235\times10^{-3}$), and $0.576$ at $Z = 92$, where the nonrelativistic formula gives $0.761$. The cubic coefficient is suppressed even more strongly: since $\gbbb(|m| = 3/2) \propto (\alpha Z)^{-2}$ and $\gbbb(|m| = 1/2) \propto \Delta E_{\mathrm{FS}}^{-2} \propto (\alpha Z)^{-8}$, the ratio scales as $(\alpha Z)^6$; with the Coulomb potential, it equals $6.28\times10^{-9}$ at $Z = 6$ and $9.55\times10^{-2}$ at $Z = 92$, i.e., $0.89\,(\alpha Z)^6$ and $1.04\,(\alpha Z)^6$, respectively. With the screening potentials, these ratios deviate from the $\alpha Z$ scaling at low $Z$, since screening affects $\Delta E_{\mathrm{FS}}$ and $\langle r_\perp^2 \rangle$ differently; with the \ZeemanReference{} potential, the quadratic (cubic) ratio of the total values equals $1.59\times10^{-3}$ ($7.75\times10^{-10}$) at $Z = 6$. At high $Z$, the results obtained with all potentials approach each other: at $Z = 92$, the quadratic (cubic) ratio of the total values lies within $0.561$--$0.562$ ($0.0849$--$0.0859$) for the Coulomb and all screening potentials.

\section{Summary}
\label{sec:summary}

In this work, the one-photon-exchange correction to the quadratic and cubic Zeeman effects has been calculated for the ground $(1s)^2 2s\,^2S_{1/2}$ state and the excited $(1s)^2 2p\,^2P_{1/2}$ and $(1s)^2 2p\,^2P_{3/2}$ states of lithium-like ions in the range $Z = 6$--$92$. The calculations are performed to all orders in $\alpha Z$ and include the contribution of the negative-energy continuum. The leading contributions have been obtained within the recursive formulation of perturbation theory with the core-Hartree, Dirac--Hartree, Kohn--Sham, and Dirac--Slater screening potentials; with the Coulomb potential, they reproduce the nonrelativistic limit. The one-photon-exchange correction, which is of first order in $1/Z$, has been evaluated with the field-dressed orbitals and energies and differentiated numerically with respect to the magnetic field. This approach avoids the lengthy explicit formulas for the cubic effect. We have analyzed the plateau of the finite-difference formulas: its right limit is set by the truncation error of the finite-difference formulas, determined by the higher-order coefficients of the expansion of the energy in $\lambda$, its left limit by the round-off noise, and both limits scale with $Z$ as derived in Sec.~\ref{sec:numerical-implementation}. The plateau is located automatically, and the relative numerical uncertainty of the finite-difference evaluation ranges from $10^{-9}$ to $2\cdot10^{-6}$. For the linear and quadratic effects, the results agree with independent calculations based on explicit perturbation-theory formulas. For the cubic effect, the results agree with an independent calculation based on a different approach. The one-photon-exchange correction substantially reduces the dependence of the results on the choice of the screening potential: for the quadratic effect, the spread is reduced by a factor of 4--7 at $Z = 6$ and 65--240 at $Z = 92$. The remaining spread, which serves as an estimate of the uncalculated higher-order interelectronic-interaction effects, does not exceed 4\% for the quadratic and 17\% for the cubic effect at $Z = 6$ and decreases rapidly with $Z$; at high $Z$ the uncertainty is dominated by the uncalculated QED corrections of relative order $\alpha/\pi$. For the $^2S_{1/2}$ state and the $^2P_{3/2}$ state with $|m| = 3/2$, which have no fine-structure partner with the same projection, the quadratic coefficient is determined by the diamagnetic term, and the cubic coefficient is of relativistic origin; as a result, the nonlinear coefficients of the $^2P_{3/2}$, $|m| = 3/2$ state are suppressed relative to those of $|m| = 1/2$ by factors of order $(\alpha Z)^2$ and $(\alpha Z)^6$, respectively. The results, presented also as the field-dependent corrections $\delta^{(2)}g$ and $\delta^{(3)}g$ to the $g$ factor, can be used in the analysis of high-precision Penning-trap measurements of the $g$ factor, where the cubic term contributes directly to the splitting of the $\pm m$ sublevels, and of the fine-structure transition energies in lithium-like ions.

%
%
\section*{Acknowledgements}

The work was supported by the Russian Science Foundation (project No. 26-22-00347).

\section*{Conflict of Interest}

The authors declare that they have no conflict of interest.
%
%


\clearpage

\begin{table*}
\renewcommand{\baselinestretch}{1}\normalsize
\caption[Second-order Zeeman effect, 2S1/2 state, m = 1/2]{\footnotesize Second-order Zeeman effect for the $^2S_{1/2}$, $m = \pm 1/2$ state of Li-like ions in terms of the dimensionless coefficient $\protect\gBB$. The leading-order term $\protect\gBBlo$, the one-photon-exchange correction $\protect\dgBBintz$, and their sum $\protect\gBBint$ are given for the \protect\ZeemanPotentials{} potentials. \protect\ZeemanSpread{} \protect\ZeemanQuadSym{}}
\label{tab:quad_2S1}
\scriptsize
\begin{ruledtabular}
\begin{tabular}{clS[table-format=2.4e1]S[table-format=-1.4e1]S[table-format=-1.4e1]S[table-format=-1.4e1]S[table-format=2.4e1]}
$Z$ & & {Coul} & {CH} & {KS} & {DS} & {DH} \\
\hline
 & \rule{0pt}{3.3ex}$\gBBlo$ & 7.2925e3 & 1.2667e4 & 1.2149e4 & 1.3055e4 & 1.1692e4 \\
6 & $\dgBBintz$ & 3.0112e3 & -0.0883e4 & -0.0219e4 & -0.1421e4 & 0.0294e4 \\
 & \rule[-1.2ex]{0pt}{0pt}$\gBBint$ & 10.3037e3 & 1.1783e4 & 1.1930e4 & 1.1634e4 & 1.1986e4 \\ \hline
 & \rule{0pt}{3.3ex}$\gBBlo$ & 4.0975e3 & 6.0760e3 & 5.8978e3 & 6.2157e3 & 5.7338e3 \\
8 & $\dgBBintz$ & 1.2701e3 & -0.2895e3 & -0.0764e3 & -0.4657e3 & 0.1019e3 \\
 & \rule[-1.2ex]{0pt}{0pt}$\gBBint$ & 5.3676e3 & 5.7866e3 & 5.8214e3 & 5.7500e3 & 5.8358e3 \\ \hline
 & \rule{0pt}{3.3ex}$\gBBlo$ & 2.6186e3 & 3.5588e3 & 3.4774e3 & 3.6242e3 & 3.4006e3 \\
10 & $\dgBBintz$ & 0.6502e3 & -0.1285e3 & -0.0350e3 & -0.2069e3 & 0.0470e3 \\
 & \rule[-1.2ex]{0pt}{0pt}$\gBBint$ & 3.2688e3 & 3.4302e3 & 3.4424e3 & 3.4173e3 & 3.4476e3 \\ \hline
 & \rule{0pt}{3.3ex}$\gBBlo$ & 1.8153e3 & 2.3342e3 & 2.2904e3 & 2.3699e3 & 2.2485e3 \\
12 & $\dgBBintz$ & 0.3762e3 & -0.0678e3 & -0.0187e3 & -0.1093e3 & 0.0255e3 \\
 & \rule[-1.2ex]{0pt}{0pt}$\gBBint$ & 2.1915e3 & 2.2663e3 & 2.2716e3 & 2.2607e3 & 2.2740e3 \\ \hline
 & \rule{0pt}{3.3ex}$\gBBlo$ & 1.3309e3 & 1.6471e3 & 1.6209e3 & 1.6687e3 & 1.5955e3 \\
14 & $\dgBBintz$ & 0.2368e3 & -0.0400e3 & -0.0111e3 & -0.0645e3 & 0.0154e3 \\
 & \rule[-1.2ex]{0pt}{0pt}$\gBBint$ & 1.5677e3 & 1.6071e3 & 1.6097e3 & 1.6042e3 & 1.6109e3 \\ \hline
 & \rule{0pt}{3.3ex}$\gBBlo$ & 1.0166e3 & 1.2233e3 & 1.2063e3 & 1.2373e3 & 1.1898e3 \\
16 & $\dgBBintz$ & 0.1586e3 & -0.0255e3 & -0.0071e3 & -0.0412e3 & 0.0101e3 \\
 & \rule[-1.2ex]{0pt}{0pt}$\gBBint$ & 1.1751e3 & 1.1977e3 & 1.1992e3 & 1.1961e3 & 1.1999e3 \\ \hline
 & \rule{0pt}{3.3ex}$\gBBlo$ & 8.0102e2 & 9.4348e2 & 9.3192e2 & 9.5315e2 & 9.2057e2 \\
18 & $\dgBBintz$ & 1.1133e2 & -0.1723e2 & -0.0478e2 & -0.2787e2 & 0.0698e2 \\
 & \rule[-1.2ex]{0pt}{0pt}$\gBBint$ & 9.1235e2 & 9.2625e2 & 9.2714e2 & 9.2528e2 & 9.2755e2 \\ \hline
 & \rule{0pt}{3.3ex}$\gBBlo$ & 6.4684e2 & 7.4914e2 & 7.4090e2 & 7.5607e2 & 7.3276e2 \\
20 & $\dgBBintz$ & 0.8112e2 & -0.1216e2 & -0.0335e2 & -0.1971e2 & 0.0504e2 \\
 & \rule[-1.2ex]{0pt}{0pt}$\gBBint$ & 7.2797e2 & 7.3698e2 & 7.3754e2 & 7.3636e2 & 7.3781e2 \\ \hline
 & \rule{0pt}{3.3ex}$\gBBlo$ & 4.4601e2 & 5.0386e2 & 4.9924e2 & 5.0777e2 & 4.9465e2 \\
24 & $\dgBBintz$ & 0.4689e2 & -0.0668e2 & -0.0180e2 & -0.1088e2 & 0.0291e2 \\
 & \rule[-1.2ex]{0pt}{0pt}$\gBBint$ & 4.9291e2 & 4.9718e2 & 4.9744e2 & 4.9689e2 & 4.9756e2 \\ \hline
 & \rule{0pt}{3.3ex}$\gBBlo$ & 2.4633e2 & 2.6997e2 & 2.6810e2 & 2.7158e2 & 2.6621e2 \\
32 & $\dgBBintz$ & 0.1972e2 & -0.0260e2 & -0.0065e2 & -0.0430e2 & 0.0127e2 \\
 & \rule[-1.2ex]{0pt}{0pt}$\gBBint$ & 2.6605e2 & 2.6737e2 & 2.6745e2 & 2.6728e2 & 2.6748e2 \\ \hline
 & \rule{0pt}{3.3ex}$\gBBlo$ & 9.4742e1 & 1.0065e2 & 1.0018e2 & 1.0107e2 & 9.9695e1 \\
50 & $\dgBBintz$ & 0.5109e1 & -0.0059e2 & -0.0010e2 & -0.0102e2 & 0.0390e1 \\
 & \rule[-1.2ex]{0pt}{0pt}$\gBBint$ & 9.9851e1 & 1.0007e2 & 1.0008e2 & 1.0005e2 & 10.0085e1 \\ \hline
 & \rule{0pt}{3.3ex}$\gBBlo$ & 4.3223e1 & 4.5271e1 & 4.5101e1 & 4.5423e1 & 4.4922e1 \\
70 & $\dgBBintz$ & 0.1815e1 & -0.0178e1 & -0.0005e1 & -0.0334e1 & 0.0176e1 \\
 & \rule[-1.2ex]{0pt}{0pt}$\gBBint$ & 4.5038e1 & 4.5093e1 & 4.5096e1 & 4.5090e1 & 4.5098e1 \\ \hline
 & \rule{0pt}{3.3ex}$\gBBlo$ & 2.8655e1 & 2.9882e1 & 2.9777e1 & 2.9978e1 & 2.9664e1 \\
82 & $\dgBBintz$ & 0.1101e1 & -0.0098e1 & 0.0010e1 & -0.0195e1 & 0.0124e1 \\
 & \rule[-1.2ex]{0pt}{0pt}$\gBBint$ & 2.9756e1 & 2.9785e1 & 2.9786e1 & 2.9783e1 & 2.9787e1 \\ \hline
 & \rule{0pt}{3.3ex}$\gBBlo$ & 2.0604e1 & 2.1440e1 & 2.1365e1 & 2.1509e1 & 2.1285e1 \\
92 & $\dgBBintz$ & 0.0756e1 & -0.0062e1 & 0.0014e1 & -0.0132e1 & 0.0096e1 \\
 & \rule[-1.2ex]{0pt}{0pt}$\gBBint$ & 2.1361e1 & 2.1378e1 & 2.1379e1 & 2.1377e1 & 2.1380e1
\end{tabular}
\end{ruledtabular}
\end{table*}

\begin{table*}
\renewcommand{\baselinestretch}{1}\normalsize
\caption[Second-order Zeeman effect, 2P1/2 state, m = 1/2]{\footnotesize Second-order Zeeman effect for the $^2P_{1/2}$, $m = \pm 1/2$ state of Li-like ions in terms of the dimensionless coefficient $\protect\gBB$. The leading-order term $\protect\gBBlo$, the one-photon-exchange correction $\protect\dgBBintz$, and their sum $\protect\gBBint$ are given for the \protect\ZeemanPotentials{} potentials. \protect\ZeemanSpread{} \protect\ZeemanQuadSym{}}
\label{tab:quad_2P1}
\scriptsize
\begin{ruledtabular}
\begin{tabular}{clS[table-format=-1.4e1]S[table-format=-1.4e1]S[table-format=-1.4e1]S[table-format=-1.4e1]S[table-format=-2.4e1]}
$Z$ & & {Coul} & {CH} & {KS} & {DS} & {DH} \\
\hline
 & \rule{0pt}{3.3ex}$\gBBlo$ & -1.9270e6 & -7.2032e6 & -6.6378e6 & -8.1674e6 & -5.5649e6 \\
6 & $\dgBBintz$ & -2.2460e6 & -0.9311e6 & -1.4837e6 & -0.0350e6 & -2.2841e6 \\
 & \rule[-1.2ex]{0pt}{0pt}$\gBBint$ & -4.1730e6 & -8.1343e6 & -8.1214e6 & -8.2024e6 & -7.8490e6 \\ \hline
 & \rule{0pt}{3.3ex}$\gBBlo$ & -6.0774e5 & -1.5354e6 & -1.4533e6 & -1.6881e6 & -1.2808e6 \\
8 & $\dgBBintz$ & -5.3209e5 & -0.1443e6 & -0.2256e6 & 0.0018e6 & -0.3675e6 \\
 & \rule[-1.2ex]{0pt}{0pt}$\gBBint$ & -11.3983e5 & -1.6797e6 & -1.6789e6 & -1.6863e6 & -1.6483e6 \\ \hline
 & \rule{0pt}{3.3ex}$\gBBlo$ & -2.4790e5 & -5.0730e5 & -4.8671e5 & -5.4737e5 & -4.4100e5 \\
10 & $\dgBBintz$ & -1.7398e5 & -0.3766e5 & -0.5814e5 & 0.0118e5 & -0.9759e5 \\
 & \rule[-1.2ex]{0pt}{0pt}$\gBBint$ & -4.2188e5 & -5.4496e5 & -5.4485e5 & -5.4619e5 & -5.3859e5 \\ \hline
 & \rule{0pt}{3.3ex}$\gBBlo$ & -1.1894e5 & -2.1334e5 & -2.0636e5 & -2.2732e5 & -1.9030e5 \\
12 & $\dgBBintz$ & -0.6973e5 & -0.1314e5 & -0.2010e5 & 0.0051e5 & -0.3436e5 \\
 & \rule[-1.2ex]{0pt}{0pt}$\gBBint$ & -1.8868e5 & -2.2648e5 & -2.2645e5 & -2.2681e5 & -2.2467e5 \\ \hline
 & \rule{0pt}{3.3ex}$\gBBlo$ & -6.3816e4 & -1.0459e5 & -1.0171e5 & -1.1045e5 & -9.4949e4 \\
14 & $\dgBBintz$ & -3.2162e4 & -0.0552e5 & -0.0839e5 & 0.0023e5 & -1.4514e4 \\
 & \rule[-1.2ex]{0pt}{0pt}$\gBBint$ & -9.5978e4 & -1.1011e5 & -1.1010e5 & -1.1022e5 & -10.9463e4 \\ \hline
 & \rule{0pt}{3.3ex}$\gBBlo$ & -3.7147e4 & -5.7012e4 & -5.5661e4 & -5.9808e4 & -5.2425e4 \\
16 & $\dgBBintz$ & -1.6436e4 & -0.2641e4 & -0.3989e4 & 0.0109e4 & -0.6963e4 \\
 & \rule[-1.2ex]{0pt}{0pt}$\gBBint$ & -5.3584e4 & -5.9653e4 & -5.9651e4 & -5.9699e4 & -5.9388e4 \\ \hline
 & \rule{0pt}{3.3ex}$\gBBlo$ & -2.3007e4 & -3.3594e4 & -3.2893e4 & -3.5061e4 & -3.1192e4 \\
18 & $\dgBBintz$ & -0.9083e4 & -0.1391e4 & -0.2091e4 & 0.0055e4 & -0.3670e4 \\
 & \rule[-1.2ex]{0pt}{0pt}$\gBBint$ & -3.2090e4 & -3.4985e4 & -3.4984e4 & -3.5006e4 & -3.4862e4 \\ \hline
 & \rule{0pt}{3.3ex}$\gBBlo$ & -1.4961e4 & -2.1008e4 & -2.0616e4 & -2.1835e4 & -1.9654e4 \\
20 & $\dgBBintz$ & -0.5339e4 & -0.0789e4 & -0.1180e4 & 0.0029e4 & -0.2080e4 \\
 & \rule[-1.2ex]{0pt}{0pt}$\gBBint$ & -2.0300e4 & -2.1796e4 & -2.1796e4 & -2.1807e4 & -2.1734e4 \\ \hline
 & \rule{0pt}{3.3ex}$\gBBlo$ & -7.0662e3 & -9.3698e3 & -9.2250e3 & -9.6804e3 & -8.8640e3 \\
24 & $\dgBBintz$ & -2.1222e3 & -0.2991e3 & -0.4440e3 & 0.0083e3 & -0.7858e3 \\
 & \rule[-1.2ex]{0pt}{0pt}$\gBBint$ & -9.1884e3 & -9.6690e3 & -9.6690e3 & -9.6721e3 & -9.6498e3 \\ \hline
 & \rule{0pt}{3.3ex}$\gBBlo$ & -2.1193e3 & -2.6216e3 & -2.5910e3 & -2.6888e3 & -2.5131e3 \\
32 & $\dgBBintz$ & -0.4895e3 & -0.0665e3 & -0.0972e3 & 0.0002e3 & -0.1719e3 \\
 & \rule[-1.2ex]{0pt}{0pt}$\gBBint$ & -2.6088e3 & -2.6881e3 & -2.6881e3 & -2.6885e3 & -2.6850e3 \\ \hline
 & \rule{0pt}{3.3ex}$\gBBlo$ & -2.9367e2 & -3.3949e2 & -3.3674e2 & -3.4577e2 & -3.2963e2 \\
50 & $\dgBBintz$ & -0.4752e2 & -0.0670e2 & -0.0946e2 & -0.0045e2 & -0.1638e2 \\
 & \rule[-1.2ex]{0pt}{0pt}$\gBBint$ & -3.4119e2 & -3.4619e2 & -3.4620e2 & -3.4621e2 & -3.4601e2 \\ \hline
 & \rule{0pt}{3.3ex}$\gBBlo$ & -5.3274e1 & -5.9980e1 & -5.9564e1 & -6.0980e1 & -5.8483e1 \\
70 & $\dgBBintz$ & -0.7288e1 & -0.1165e1 & -0.1583e1 & -0.0169e1 & -0.2642e1 \\
 & \rule[-1.2ex]{0pt}{0pt}$\gBBint$ & -6.0561e1 & -6.1145e1 & -6.1147e1 & -6.1149e1 & -6.1125e1 \\ \hline
 & \rule{0pt}{3.3ex}$\gBBlo$ & -2.0227e1 & -2.2708e1 & -2.2548e1 & -2.3108e1 & -2.2132e1 \\
82 & $\dgBBintz$ & -0.2766e1 & -0.0488e1 & -0.0649e1 & -0.0089e1 & -0.1057e1 \\
 & \rule[-1.2ex]{0pt}{0pt}$\gBBint$ & -2.2992e1 & -2.3196e1 & -2.3197e1 & -2.3197e1 & -2.3189e1 \\ \hline
 & \rule{0pt}{3.3ex}$\gBBlo$ & -8.5666 & -9.6793 & -9.6035 & -9.8747 & -9.4082 \\
92 & $\dgBBintz$ & -1.2673 & -0.2458 & -0.3221 & -0.0512 & -0.5133 \\
 & \rule[-1.2ex]{0pt}{0pt}$\gBBint$ & -9.8339 & -9.9251 & -9.9256 & -9.9258 & -9.9215
\end{tabular}
\end{ruledtabular}
\end{table*}

\begin{table*}
\renewcommand{\baselinestretch}{1}\normalsize
\caption[Second-order Zeeman effect, 2P3/2 state, m = 1/2]{\footnotesize Second-order Zeeman effect for the $^2P_{3/2}$, $m = \pm 1/2$ state of Li-like ions in terms of the dimensionless coefficient $\protect\gBB$. The leading-order term $\protect\gBBlo$, the one-photon-exchange correction $\protect\dgBBintz$, and their sum $\protect\gBBint$ are given for the \protect\ZeemanPotentials{} potentials. \protect\ZeemanSpread{} \protect\ZeemanQuadSym{}}
\label{tab:quad_2P3_1}
\scriptsize
\begin{ruledtabular}
\begin{tabular}{clS[table-format=2.4e1]S[table-format=1.4e1]S[table-format=2.4e1]S[table-format=-1.4e1]S[table-format=2.4e1]}
$Z$ & & {Coul} & {CH} & {KS} & {DS} & {DH} \\
\hline
 & \rule{0pt}{3.3ex}$\gBBlo$ & 1.9363e6 & 7.2235e6 & 6.6572e6 & 8.1880e6 & 5.5832e6 \\
6 & $\dgBBintz$ & 2.2514e6 & 0.9300e6 & 1.4834e6 & 0.0335e6 & 2.2849e6 \\
 & \rule[-1.2ex]{0pt}{0pt}$\gBBint$ & 4.1877e6 & 8.1536e6 & 8.1407e6 & 8.2215e6 & 7.8682e6 \\ \hline
 & \rule{0pt}{3.3ex}$\gBBlo$ & 6.1301e5 & 1.5445e6 & 1.4621e6 & 1.6974e6 & 1.2893e6 \\
8 & $\dgBBintz$ & 5.3436e5 & 0.1440e6 & 0.2255e6 & -0.0024e6 & 0.3678e6 \\
 & \rule[-1.2ex]{0pt}{0pt}$\gBBint$ & 11.4737e5 & 1.6885e6 & 1.6877e6 & 1.6950e6 & 1.6570e6 \\ \hline
 & \rule{0pt}{3.3ex}$\gBBlo$ & 2.5127e5 & 5.1243e5 & 4.9173e5 & 5.5257e5 & 4.4585e5 \\
10 & $\dgBBintz$ & 1.7514e5 & 0.3751e5 & 0.5810e5 & -0.0141e5 & 0.9772e5 \\
 & \rule[-1.2ex]{0pt}{0pt}$\gBBint$ & 4.2641e5 & 5.4994e5 & 5.4982e5 & 5.5116e5 & 5.4357e5 \\ \hline
 & \rule{0pt}{3.3ex}$\gBBlo$ & 1.2128e5 & 2.1664e5 & 2.0959e5 & 2.3065e5 & 1.9344e5 \\
12 & $\dgBBintz$ & 0.7041e5 & 0.1306e5 & 0.2007e5 & -0.0063e5 & 0.3443e5 \\
 & \rule[-1.2ex]{0pt}{0pt}$\gBBint$ & 1.9169e5 & 2.2969e5 & 2.2967e5 & 2.3002e5 & 2.2788e5 \\ \hline
 & \rule{0pt}{3.3ex}$\gBBlo$ & 6.5530e4 & 1.0688e5 & 1.0397e5 & 1.1276e5 & 9.7151e4 \\
14 & $\dgBBintz$ & 3.2586e4 & 0.0547e5 & 0.0837e5 & -0.0030e5 & 1.4556e4 \\
 & \rule[-1.2ex]{0pt}{0pt}$\gBBint$ & 9.8116e4 & 1.1235e5 & 1.1234e5 & 1.1246e5 & 11.1706e4 \\ \hline
 & \rule{0pt}{3.3ex}$\gBBlo$ & 3.8457e4 & 5.8696e4 & 5.7323e4 & 6.1506e4 & 5.4052e4 \\
16 & $\dgBBintz$ & 1.6720e4 & 0.2611e4 & 0.3981e4 & -0.0155e4 & 0.6990e4 \\
 & \rule[-1.2ex]{0pt}{0pt}$\gBBint$ & 5.5177e4 & 6.1307e4 & 6.1305e4 & 6.1352e4 & 6.1042e4 \\ \hline
 & \rule{0pt}{3.3ex}$\gBBlo$ & 2.4040e4 & 3.4883e4 & 3.4167e4 & 3.6360e4 & 3.2442e4 \\
18 & $\dgBBintz$ & 0.9283e4 & 0.1371e4 & 0.2086e4 & -0.0086e4 & 0.3689e4 \\
 & \rule[-1.2ex]{0pt}{0pt}$\gBBint$ & 3.3322e4 & 3.6254e4 & 3.6253e4 & 3.6274e4 & 3.6131e4 \\ \hline
 & \rule{0pt}{3.3ex}$\gBBlo$ & 1.5795e4 & 2.2025e4 & 2.1623e4 & 2.2860e4 & 2.0644e4 \\
20 & $\dgBBintz$ & 0.5484e4 & 0.0775e4 & 0.1177e4 & -0.0050e4 & 0.2094e4 \\
 & \rule[-1.2ex]{0pt}{0pt}$\gBBint$ & 2.1279e4 & 2.2800e4 & 2.2800e4 & 2.2810e4 & 2.2738e4 \\ \hline
 & \rule{0pt}{3.3ex}$\gBBlo$ & 7.6421e3 & 1.0049e4 & 9.8983e3 & 1.0364e4 & 9.5278e3 \\
24 & $\dgBBintz$ & 2.2066e3 & 0.0292e4 & 0.4422e3 & -0.0020e4 & 0.7936e3 \\
 & \rule[-1.2ex]{0pt}{0pt}$\gBBint$ & 9.8487e3 & 1.0340e4 & 10.3405e3 & 1.0343e4 & 10.3213e3 \\ \hline
 & \rule{0pt}{3.3ex}$\gBBlo$ & 2.4372e3 & 2.9828e3 & 2.9498e3 & 3.0516e3 & 2.8681e3 \\
32 & $\dgBBintz$ & 0.5252e3 & 0.0636e3 & 0.0967e3 & -0.0048e3 & 0.1753e3 \\
 & \rule[-1.2ex]{0pt}{0pt}$\gBBint$ & 2.9624e3 & 3.0464e3 & 3.0465e3 & 3.0468e3 & 3.0434e3 \\ \hline
 & \rule{0pt}{3.3ex}$\gBBlo$ & 4.1795e2 & 4.7429e2 & 4.7095e2 & 4.8102e2 & 4.6287e2 \\
50 & $\dgBBintz$ & 0.5695e2 & 0.0619e2 & 0.0954e2 & -0.0052e2 & 0.1744e2 \\
 & \rule[-1.2ex]{0pt}{0pt}$\gBBint$ & 4.7491e2 & 4.8048e2 & 4.8049e2 & 4.8050e2 & 4.8031e2 \\ \hline
 & \rule{0pt}{3.3ex}$\gBBlo$ & 1.1128e2 & 1.2169e2 & 1.2106e2 & 1.2286e2 & 1.1962e2 \\
70 & $\dgBBintz$ & 0.1075e2 & 0.0108e2 & 0.0172e2 & -0.0009e2 & 0.0313e2 \\
 & \rule[-1.2ex]{0pt}{0pt}$\gBBint$ & 1.2204e2 & 1.2277e2 & 1.2278e2 & 1.2278e2 & 1.2276e2 \\ \hline
 & \rule{0pt}{3.3ex}$\gBBlo$ & 5.9467e1 & 6.4201e1 & 6.3901e1 & 6.4713e1 & 6.3265e1 \\
82 & $\dgBBintz$ & 0.4928e1 & 0.0479e1 & 0.0782e1 & -0.0033e1 & 0.1410e1 \\
 & \rule[-1.2ex]{0pt}{0pt}$\gBBint$ & 6.4395e1 & 6.4680e1 & 6.4682e1 & 6.4680e1 & 6.4675e1 \\ \hline
 & \rule{0pt}{3.3ex}$\gBBlo$ & 3.7399e1 & 4.0074e1 & 3.9895e1 & 4.0353e1 & 3.9544e1 \\
92 & $\dgBBintz$ & 0.2797e1 & 0.0266e1 & 0.0446e1 & -0.0013e1 & 0.0794e1 \\
 & \rule[-1.2ex]{0pt}{0pt}$\gBBint$ & 4.0196e1 & 4.0340e1 & 4.0341e1 & 4.0340e1 & 4.0338e1
\end{tabular}
\end{ruledtabular}
\end{table*}

\begin{table*}
\renewcommand{\baselinestretch}{1}\normalsize
\caption[Second-order Zeeman effect, 2P3/2 state, m = 3/2]{\footnotesize Second-order Zeeman effect for the $^2P_{3/2}$, $m = \pm 3/2$ state of Li-like ions in terms of the dimensionless coefficient $\protect\gBB$. The leading-order term $\protect\gBBlo$, the one-photon-exchange correction $\protect\dgBBintz$, and their sum $\protect\gBBint$ are given for the \protect\ZeemanPotentials{} potentials. \protect\ZeemanSpread{} \protect\ZeemanQuadSym{}}
\label{tab:quad_2P3_3}
\scriptsize
\begin{ruledtabular}
\begin{tabular}{clS[table-format=2.4e1]S[table-format=-1.4e1]S[table-format=-1.4e1]S[table-format=-1.4e1]S[table-format=1.4e1]}
$Z$ & & {Coul} & {CH} & {KS} & {DS} & {DH} \\
\hline
 & \rule{0pt}{3.3ex}$\gBBlo$ & 6.2544e3 & 1.3516e4 & 1.3414e4 & 1.3925e4 & 1.2782e4 \\
6 & $\dgBBintz$ & 3.5790e3 & -0.0716e4 & -0.0500e4 & -0.1172e4 & 0.0232e4 \\
 & \rule[-1.2ex]{0pt}{0pt}$\gBBint$ & 9.8334e3 & 1.2800e4 & 1.2913e4 & 1.2753e4 & 1.3014e4 \\ \hline
 & \rule{0pt}{3.3ex}$\gBBlo$ & 3.5158e3 & 6.0539e3 & 6.0246e3 & 6.2000e3 & 5.8083e3 \\
8 & $\dgBBintz$ & 1.5102e3 & -0.2367e3 & -0.1814e3 & -0.3955e3 & 0.0594e3 \\
 & \rule[-1.2ex]{0pt}{0pt}$\gBBint$ & 5.0261e3 & 5.8173e3 & 5.8432e3 & 5.8046e3 & 5.8678e3 \\ \hline
 & \rule{0pt}{3.3ex}$\gBBlo$ & 2.2483e3 & 3.4228e3 & 3.4107e3 & 3.4907e3 & 3.3122e3 \\
10 & $\dgBBintz$ & 0.7735e3 & -0.1052e3 & -0.0843e3 & -0.1778e3 & 0.0229e3 \\
 & \rule[-1.2ex]{0pt}{0pt}$\gBBint$ & 3.0217e3 & 3.3176e3 & 3.3264e3 & 3.3129e3 & 3.3351e3 \\ \hline
 & \rule{0pt}{3.3ex}$\gBBlo$ & 1.5597e3 & 2.1978e3 & 2.1917e3 & 2.2347e3 & 2.1388e3 \\
12 & $\dgBBintz$ & 0.4478e3 & -0.0555e3 & -0.0456e3 & -0.0945e3 & 0.0111e3 \\
 & \rule[-1.2ex]{0pt}{0pt}$\gBBint$ & 2.0075e3 & 2.1423e3 & 2.1461e3 & 2.1402e3 & 2.1499e3 \\ \hline
 & \rule{0pt}{3.3ex}$\gBBlo$ & 1.1445e3 & 1.5293e3 & 1.5259e3 & 1.5515e3 & 1.4942e3 \\
14 & $\dgBBintz$ & 0.2821e3 & -0.0327e3 & -0.0273e3 & -0.0560e3 & 0.0063e3 \\
 & \rule[-1.2ex]{0pt}{0pt}$\gBBint$ & 1.4266e3 & 1.4967e3 & 1.4985e3 & 1.4956e3 & 1.5005e3 \\ \hline
 & \rule{0pt}{3.3ex}$\gBBlo$ & 8.7506e2 & 1.1249e3 & 1.1227e3 & 1.1392e3 & 1.1023e3 \\
16 & $\dgBBintz$ & 1.8909e2 & -0.0208e3 & -0.0176e3 & -0.0358e3 & 0.0039e3 \\
 & \rule[-1.2ex]{0pt}{0pt}$\gBBint$ & 10.6415e2 & 1.1041e3 & 1.1051e3 & 1.1035e3 & 1.1062e3 \\ \hline
 & \rule{0pt}{3.3ex}$\gBBlo$ & 6.9032e2 & 8.6162e2 & 8.6018e2 & 8.7145e2 & 8.4627e2 \\
18 & $\dgBBintz$ & 1.3288e2 & -0.1401e2 & -0.1195e2 & -0.2422e2 & 0.0261e2 \\
 & \rule[-1.2ex]{0pt}{0pt}$\gBBint$ & 8.2320e2 & 8.4761e2 & 8.4823e2 & 8.4723e2 & 8.4888e2 \\ \hline
 & \rule{0pt}{3.3ex}$\gBBlo$ & 5.5817e2 & 6.8073e2 & 6.7972e2 & 6.8774e2 & 6.6982e2 \\
20 & $\dgBBintz$ & 0.9693e2 & -0.0986e2 & -0.0846e2 & -0.1712e2 & 0.0185e2 \\
 & \rule[-1.2ex]{0pt}{0pt}$\gBBint$ & 6.5510e2 & 6.7087e2 & 6.7126e2 & 6.7062e2 & 6.7167e2 \\ \hline
 & \rule{0pt}{3.3ex}$\gBBlo$ & 3.8604e2 & 4.5503e2 & 4.5448e2 & 4.5896e2 & 4.4895e2 \\
24 & $\dgBBintz$ & 0.5618e2 & -0.0539e2 & -0.0466e2 & -0.0943e2 & 0.0106e2 \\
 & \rule[-1.2ex]{0pt}{0pt}$\gBBint$ & 4.4221e2 & 4.4964e2 & 4.4982e2 & 4.4953e2 & 4.5001e2 \\ \hline
 & \rule{0pt}{3.3ex}$\gBBlo$ & 2.1488e2 & 2.4303e2 & 2.4282e2 & 2.4462e2 & 2.4059e2 \\
32 & $\dgBBintz$ & 0.2379e2 & -0.0207e2 & -0.0180e2 & -0.0369e2 & 0.0048e2 \\
 & \rule[-1.2ex]{0pt}{0pt}$\gBBint$ & 2.3867e2 & 2.4096e2 & 2.4101e2 & 2.4092e2 & 2.4107e2 \\ \hline
 & \rule{0pt}{3.3ex}$\gBBlo$ & 8.4978e1 & 9.2109e1 & 9.2055e1 & 9.2500e1 & 9.1507e1 \\
50 & $\dgBBintz$ & 0.6305e1 & -0.0447e1 & -0.0384e1 & -0.0843e1 & 0.0173e1 \\
 & \rule[-1.2ex]{0pt}{0pt}$\gBBint$ & 9.1283e1 & 9.1662e1 & 9.1671e1 & 9.1656e1 & 9.1680e1 \\ \hline
 & \rule{0pt}{3.3ex}$\gBBlo$ & 4.0867e1 & 4.3425e1 & 4.3405e1 & 4.3558e1 & 4.3216e1 \\
70 & $\dgBBintz$ & 0.2334e1 & -0.0124e1 & -0.0102e1 & -0.0259e1 & 0.0090e1 \\
 & \rule[-1.2ex]{0pt}{0pt}$\gBBint$ & 4.3201e1 & 4.3301e1 & 4.3303e1 & 4.3299e1 & 4.3306e1 \\ \hline
 & \rule{0pt}{3.3ex}$\gBBlo$ & 2.8421e1 & 3.0004e1 & 2.9991e1 & 3.0083e1 & 2.9878e1 \\
82 & $\dgBBintz$ & 0.1467e1 & -0.0062e1 & -0.0048e1 & -0.0142e1 & 0.0066e1 \\
 & \rule[-1.2ex]{0pt}{0pt}$\gBBint$ & 2.9888e1 & 2.9942e1 & 2.9943e1 & 2.9941e1 & 2.9944e1 \\ \hline
 & \rule{0pt}{3.3ex}$\gBBlo$ & 2.1559e1 & 2.2677e1 & 2.2668e1 & 2.2730e1 & 2.2591e1 \\
92 & $\dgBBintz$ & 0.1048e1 & -0.0035e1 & -0.0025e1 & -0.0089e1 & 0.0053e1 \\
 & \rule[-1.2ex]{0pt}{0pt}$\gBBint$ & 2.2608e1 & 2.2642e1 & 2.2643e1 & 2.2641e1 & 2.2644e1
\end{tabular}
\end{ruledtabular}
\end{table*}

\begin{table*}
\renewcommand{\baselinestretch}{1}\normalsize
\caption[Third-order Zeeman effect, 2S1/2 state, m = 1/2]{\footnotesize Third-order Zeeman effect for the $^2S_{1/2}$, $m = 1/2$ state of Li-like ions in terms of the dimensionless coefficient $\protect\gBBB$. The leading-order term $\protect\gBBBlo$, the one-photon-exchange correction $\protect\dgBBBintz$, and their sum $\protect\gBBBint$ are given for the \protect\ZeemanPotentials{} potentials. \protect\ZeemanSpread{} \protect\ZeemanCubSym{}}
\label{tab:cub_2S1}
\scriptsize
\begin{ruledtabular}
\begin{tabular}{clS[table-format=-1.4e1]S[table-format=-1.4e1]S[table-format=-1.4e1]S[table-format=-1.4e1]S[table-format=-1.4e1]}
$Z$ & & {Coul} & {CH} & {KS} & {DS} & {DH} \\
\hline
 & \rule{0pt}{3.3ex}$\gBBBlo$ & -2.0466e4 & -3.6862e4 & -3.5092e4 & -3.8208e4 & -3.3808e4 \\
6 & $\dgBBBintz$ & -0.9221e4 & 0.2244e4 & 0.0080e4 & 0.4098e4 & -0.1301e4 \\
 & \rule[-1.2ex]{0pt}{0pt}$\gBBBint$ & -2.9686e4 & -3.4618e4 & -3.5013e4 & -3.4110e4 & -3.5109e4 \\ \hline
 & \rule{0pt}{3.3ex}$\gBBBlo$ & -1.1499e4 & -1.7493e4 & -1.6898e4 & -1.7962e4 & -1.6442e4 \\
8 & $\dgBBBintz$ & -0.3889e4 & 0.0711e4 & 0.0025e4 & 0.1300e4 & -0.0456e4 \\
 & \rule[-1.2ex]{0pt}{0pt}$\gBBBint$ & -1.5389e4 & -1.6781e4 & -1.6873e4 & -1.6662e4 & -1.6898e4 \\ \hline
 & \rule{0pt}{3.3ex}$\gBBBlo$ & -7.3494e3 & -1.0186e4 & -9.9180e3 & -1.0402e4 & -9.7058e3 \\
10 & $\dgBBBintz$ & -1.9911e3 & 0.0310e4 & 0.0105e3 & 0.0568e4 & -0.2110e3 \\
 & \rule[-1.2ex]{0pt}{0pt}$\gBBBint$ & -9.3405e3 & -0.9876e4 & -9.9075e3 & -0.9835e4 & -9.9168e3 \\ \hline
 & \rule{0pt}{3.3ex}$\gBBBlo$ & -5.0950e3 & -6.6570e3 & -6.5138e3 & -6.7739e3 & -6.3983e3 \\
12 & $\dgBBBintz$ & -1.1520e3 & 0.1619e3 & 0.0051e3 & 0.2966e3 & -0.1146e3 \\
 & \rule[-1.2ex]{0pt}{0pt}$\gBBBint$ & -6.2470e3 & -6.4951e3 & -6.5088e3 & -6.4773e3 & -6.5129e3 \\ \hline
 & \rule{0pt}{3.3ex}$\gBBBlo$ & -3.7356e3 & -4.6860e3 & -4.6007e3 & -4.7562e3 & -4.5309e3 \\
14 & $\dgBBBintz$ & -0.7253e3 & 0.0947e3 & 0.0026e3 & 0.1739e3 & -0.0693e3 \\
 & \rule[-1.2ex]{0pt}{0pt}$\gBBBint$ & -4.4610e3 & -4.5912e3 & -4.5981e3 & -4.5823e3 & -4.6002e3 \\ \hline
 & \rule{0pt}{3.3ex}$\gBBBlo$ & -2.8534e3 & -3.4740e3 & -3.4192e3 & -3.5195e3 & -3.3739e3 \\
16 & $\dgBBBintz$ & -0.4858e3 & 0.0600e3 & 0.0014e3 & 0.1104e3 & -0.0451e3 \\
 & \rule[-1.2ex]{0pt}{0pt}$\gBBBint$ & -3.3392e3 & -3.4140e3 & -3.4178e3 & -3.4090e3 & -3.4190e3 \\ \hline
 & \rule{0pt}{3.3ex}$\gBBBlo$ & -2.2485e3 & -2.6759e3 & -2.6386e3 & -2.7070e3 & -2.6075e3 \\
18 & $\dgBBBintz$ & -0.3411e3 & 0.0403e3 & 0.0007e3 & 0.0744e3 & -0.0311e3 \\
 & \rule[-1.2ex]{0pt}{0pt}$\gBBBint$ & -2.5896e3 & -2.6356e3 & -2.6379e3 & -2.6326e3 & -2.6386e3 \\ \hline
 & \rule{0pt}{3.3ex}$\gBBBlo$ & -1.8159e3 & -2.1226e3 & -2.0960e3 & -2.1448e3 & -2.0738e3 \\
20 & $\dgBBBintz$ & -0.2486e3 & 0.0283e3 & 0.0004e3 & 0.0524e3 & -0.0224e3 \\
 & \rule[-1.2ex]{0pt}{0pt}$\gBBBint$ & -2.0644e3 & -2.0942e3 & -2.0957e3 & -2.0924e3 & -2.0961e3 \\ \hline
 & \rule{0pt}{3.3ex}$\gBBBlo$ & -1.2523e3 & -1.4255e3 & -1.4107e3 & -1.4380e3 & -1.3982e3 \\
24 & $\dgBBBintz$ & -0.1437e3 & 0.0154e3 & 0.0000e3 & 0.0288e3 & -0.0128e3 \\
 & \rule[-1.2ex]{0pt}{0pt}$\gBBBint$ & -1.3960e3 & -1.4101e3 & -1.4108e3 & -1.4092e3 & -1.4110e3 \\ \hline
 & \rule{0pt}{3.3ex}$\gBBBlo$ & -6.9187e2 & -7.6267e2 & -7.5670e2 & -7.6775e2 & -7.5157e2 \\
32 & $\dgBBBintz$ & -0.6050e2 & 0.0592e2 & -0.0024e2 & 0.1126e2 & -0.0544e2 \\
 & \rule[-1.2ex]{0pt}{0pt}$\gBBBint$ & -7.5237e2 & -7.5674e2 & -7.5694e2 & -7.5649e2 & -7.5701e2 \\ \hline
 & \rule{0pt}{3.3ex}$\gBBBlo$ & -2.6648e2 & -2.8419e2 & -2.8270e2 & -2.8549e2 & -2.8139e2 \\
50 & $\dgBBBintz$ & -0.1572e2 & 0.0128e2 & -0.0024e2 & 0.0262e2 & -0.0157e2 \\
 & \rule[-1.2ex]{0pt}{0pt}$\gBBBint$ & -2.8219e2 & -2.8291e2 & -2.8294e2 & -2.8287e2 & -2.8295e2 \\ \hline
 & \rule{0pt}{3.3ex}$\gBBBlo$ & -1.2190e2 & -1.2806e2 & -1.2753e2 & -1.2853e2 & -1.2704e2 \\
70 & $\dgBBBintz$ & -0.0561e2 & 0.0036e2 & -0.0018e2 & 0.0084e2 & -0.0066e2 \\
 & \rule[-1.2ex]{0pt}{0pt}$\gBBBint$ & -1.2751e2 & -1.2770e2 & -1.2771e2 & -1.2769e2 & -1.2771e2 \\ \hline
 & \rule{0pt}{3.3ex}$\gBBBlo$ & -8.1019e1 & -8.4718e1 & -8.4391e1 & -8.5011e1 & -8.4087e1 \\
82 & $\dgBBBintz$ & -0.3416e1 & 0.0184e1 & -0.0147e1 & 0.0483e1 & -0.0453e1 \\
 & \rule[-1.2ex]{0pt}{0pt}$\gBBBint$ & -8.4436e1 & -8.4534e1 & -8.4538e1 & -8.4528e1 & -8.4540e1 \\ \hline
 & \rule{0pt}{3.3ex}$\gBBBlo$ & -5.8417e1 & -6.0944e1 & -6.0714e1 & -6.1153e1 & -6.0496e1 \\
92 & $\dgBBBintz$ & -0.2356e1 & 0.0109e1 & -0.0124e1 & 0.0321e1 & -0.0343e1 \\
 & \rule[-1.2ex]{0pt}{0pt}$\gBBBint$ & -6.0773e1 & -6.0835e1 & -6.0838e1 & -6.0831e1 & -6.0839e1
\end{tabular}
\end{ruledtabular}
\end{table*}

\begin{table*}
\renewcommand{\baselinestretch}{1}\normalsize
\caption[Third-order Zeeman effect, 2P1/2 state, m = 1/2]{\footnotesize Third-order Zeeman effect for the $^2P_{1/2}$, $m = 1/2$ state of Li-like ions in terms of the dimensionless coefficient $\protect\gBBB$. The leading-order term $\protect\gBBBlo$, the one-photon-exchange correction $\protect\dgBBBintz$, and their sum $\protect\gBBBint$ are given for the \protect\ZeemanPotentials{} potentials. \protect\ZeemanSpread{} \protect\ZeemanCubSym{}}
\label{tab:cub_2P1}
\scriptsize
\begin{ruledtabular}
\begin{tabular}{clS[table-format=2.4e2]S[table-format=1.4e2]S[table-format=1.4e2]S[table-format=-1.4e2]S[table-format=1.4e2]}
$Z$ & & {Coul} & {CH} & {KS} & {DS} & {DH} \\
\hline
 & \rule{0pt}{3.3ex}$\gBBBlo$ & 5.6139e12 & 7.8183e13 & 6.6413e13 & 1.0047e14 & 4.6709e13 \\
6 & $\dgBBBintz$ & 13.0607e12 & 2.0151e13 & 2.9608e13 & 0.0083e14 & 3.8245e13 \\
 & \rule[-1.2ex]{0pt}{0pt}$\gBBBint$ & 18.6746e12 & 9.8335e13 & 9.6021e13 & 1.0130e14 & 8.4954e13 \\ \hline
 & \rule{0pt}{3.3ex}$\gBBBlo$ & 5.6185e11 & 3.5701e12 & 3.1999e12 & 4.3129e12 & 2.4877e12 \\
8 & $\dgBBBintz$ & 9.8035e11 & 0.6668e12 & 0.9879e12 & -0.0116e12 & 1.4202e12 \\
 & \rule[-1.2ex]{0pt}{0pt}$\gBBBint$ & 15.4221e11 & 4.2370e12 & 4.1879e12 & 4.3013e12 & 3.9079e12 \\ \hline
 & \rule{0pt}{3.3ex}$\gBBBlo$ & 9.4226e10 & 3.9237e11 & 3.6138e11 & 4.5640e11 & 2.9704e11 \\
10 & $\dgBBBintz$ & 13.1528e10 & 0.5763e11 & 0.8550e11 & -0.0227e11 & 1.3037e11 \\
 & \rule[-1.2ex]{0pt}{0pt}$\gBBBint$ & 22.5754e10 & 4.5000e11 & 4.4688e11 & 4.5413e11 & 4.2740e11 \\ \hline
 & \rule{0pt}{3.3ex}$\gBBBlo$ & 2.1903e10 & 6.9987e10 & 6.5528e10 & 7.9372e10 & 5.5808e10 \\
12 & $\dgBBBintz$ & 2.5478e10 & 0.8479e10 & 1.2577e10 & -0.0423e10 & 1.9904e10 \\
 & \rule[-1.2ex]{0pt}{0pt}$\gBBBint$ & 4.7381e10 & 7.8466e10 & 7.8104e10 & 7.8949e10 & 7.5712e10 \\ \hline
 & \rule{0pt}{3.3ex}$\gBBBlo$ & 6.3777e9 & 1.6994e10 & 1.6087e10 & 1.8927e10 & 1.4042e10 \\
14 & $\dgBBBintz$ & 6.3591e9 & 0.1753e10 & 0.2598e10 & -0.0098e10 & 0.4218e10 \\
 & \rule[-1.2ex]{0pt}{0pt}$\gBBBint$ & 12.7368e9 & 1.8746e10 & 1.8685e10 & 1.8829e10 & 1.8261e10 \\ \hline
 & \rule{0pt}{3.3ex}$\gBBBlo$ & 2.1899e9 & 5.1112e9 & 4.8768e9 & 5.6160e9 & 4.3347e9 \\
16 & $\dgBBBintz$ & 1.9106e9 & 0.4591e9 & 0.6799e9 & -0.0272e9 & 1.1249e9 \\
 & \rule[-1.2ex]{0pt}{0pt}$\gBBBint$ & 4.1005e9 & 5.5703e9 & 5.5567e9 & 5.5889e9 & 5.4596e9 \\ \hline
 & \rule{0pt}{3.3ex}$\gBBBlo$ & 8.5278e8 & 1.7995e9 & 1.7271e9 & 1.9565e9 & 1.5566e9 \\
18 & $\dgBBBintz$ & 6.6137e8 & 0.1432e9 & 0.2119e9 & -0.0088e9 & 0.3555e9 \\
 & \rule[-1.2ex]{0pt}{0pt}$\gBBBint$ & 15.1415e8 & 1.9427e9 & 1.9390e9 & 1.9477e9 & 1.9121e9 \\ \hline
 & \rule{0pt}{3.3ex}$\gBBBlo$ & 3.6674e8 & 7.1482e8 & 6.8927e8 & 7.7069e8 & 6.2806e8 \\
20 & $\dgBBBintz$ & 2.5600e8 & 0.5107e8 & 0.7547e8 & -0.0321e8 & 1.2808e8 \\
 & \rule[-1.2ex]{0pt}{0pt}$\gBBBint$ & 6.2274e8 & 7.6589e8 & 7.6475e8 & 7.6748e8 & 7.5613e8 \\ \hline
 & \rule{0pt}{3.3ex}$\gBBBlo$ & 8.5091e7 & 1.4755e8 & 1.4324e8 & 1.5710e8 & 1.3266e8 \\
24 & $\dgBBBintz$ & 4.9506e7 & 0.0876e8 & 0.1291e8 & -0.0056e8 & 0.2227e8 \\
 & \rule[-1.2ex]{0pt}{0pt}$\gBBBint$ & 13.4597e7 & 1.5631e8 & 1.5616e8 & 1.5653e8 & 1.5493e8 \\ \hline
 & \rule{0pt}{3.3ex}$\gBBBlo$ & 8.4610e6 & 1.2721e7 & 1.2451e7 & 1.3334e7 & 1.1764e7 \\
32 & $\dgBBBintz$ & 3.6950e6 & 0.0566e7 & 0.0829e7 & -0.0037e7 & 0.1459e7 \\
 & \rule[-1.2ex]{0pt}{0pt}$\gBBBint$ & 12.1560e6 & 1.3287e7 & 1.3281e7 & 1.3298e7 & 1.3222e7 \\ \hline
 & \rule{0pt}{3.3ex}$\gBBBlo$ & 2.3093e5 & 2.9911e5 & 2.9530e5 & 3.0838e5 & 2.8494e5 \\
50 & $\dgBBBintz$ & 0.6496e5 & 0.0866e5 & 0.1244e5 & -0.0051e5 & 0.2226e5 \\
 & \rule[-1.2ex]{0pt}{0pt}$\gBBBint$ & 2.9589e5 & 3.0777e5 & 3.0773e5 & 3.0786e5 & 3.0719e5 \\ \hline
 & \rule{0pt}{3.3ex}$\gBBBlo$ & 1.4445e4 & 1.7414e4 & 1.7266e4 & 1.7815e4 & 1.6832e4 \\
70 & $\dgBBBintz$ & 0.2969e4 & 0.0380e4 & 0.0529e4 & -0.0018e4 & 0.0947e4 \\
 & \rule[-1.2ex]{0pt}{0pt}$\gBBBint$ & 1.7414e4 & 1.7795e4 & 1.7795e4 & 1.7797e4 & 1.7779e4 \\ \hline
 & \rule{0pt}{3.3ex}$\gBBBlo$ & 3.7267e3 & 4.3866e3 & 4.3557e3 & 4.4770e3 & 4.2609e3 \\
82 & $\dgBBBintz$ & 0.6724e3 & 0.0866e3 & 0.1176e3 & -0.0034e3 & 0.2096e3 \\
 & \rule[-1.2ex]{0pt}{0pt}$\gBBBint$ & 4.3991e3 & 4.4732e3 & 4.4733e3 & 4.4736e3 & 4.4705e3 \\ \hline
 & \rule{0pt}{3.3ex}$\gBBBlo$ & 1.3272e3 & 1.5416e3 & 1.5321e3 & 1.5718e3 & 1.5015e3 \\
92 & $\dgBBBintz$ & 0.2213e3 & 0.0290e3 & 0.0386e3 & -0.0011e3 & 0.0684e3 \\
 & \rule[-1.2ex]{0pt}{0pt}$\gBBBint$ & 1.5485e3 & 1.5706e3 & 1.5707e3 & 1.5707e3 & 1.5699e3
\end{tabular}
\end{ruledtabular}
\end{table*}

\begin{table*}
\renewcommand{\baselinestretch}{1}\normalsize
\caption[Third-order Zeeman effect, 2P3/2 state, m = 1/2]{\footnotesize Third-order Zeeman effect for the $^2P_{3/2}$, $m = 1/2$ state of Li-like ions in terms of the dimensionless coefficient $\protect\gBBB$. The leading-order term $\protect\gBBBlo$, the one-photon-exchange correction $\protect\dgBBBintz$, and their sum $\protect\gBBBint$ are given for the \protect\ZeemanPotentials{} potentials. \protect\ZeemanSpread{} \protect\ZeemanCubSym{}}
\label{tab:cub_2P3_1}
\scriptsize
\begin{ruledtabular}
\begin{tabular}{clS[table-format=-2.4e2]S[table-format=-1.4e2]S[table-format=-1.4e2]S[table-format=-1.4e2]S[table-format=-1.4e2]}
$Z$ & & {Coul} & {CH} & {KS} & {DS} & {DH} \\
\hline
 & \rule{0pt}{3.3ex}$\gBBBlo$ & -5.6139e12 & -7.8183e13 & -6.6400e13 & -1.0047e14 & -4.6696e13 \\
6 & $\dgBBBintz$ & -13.0607e12 & -2.0151e13 & -2.9616e13 & -0.0083e14 & -3.8248e13 \\
 & \rule[-1.2ex]{0pt}{0pt}$\gBBBint$ & -18.6746e12 & -9.8335e13 & -9.6015e13 & -1.0130e14 & -8.4944e13 \\ \hline
 & \rule{0pt}{3.3ex}$\gBBBlo$ & -5.6185e11 & -3.5701e12 & -3.1990e12 & -4.3125e12 & -2.4867e12 \\
8 & $\dgBBBintz$ & -9.8035e11 & -0.6668e12 & -0.9886e12 & 0.0112e12 & -1.4207e12 \\
 & \rule[-1.2ex]{0pt}{0pt}$\gBBBint$ & -15.4221e11 & -4.2370e12 & -4.1876e12 & -4.3013e12 & -3.9074e12 \\ \hline
 & \rule{0pt}{3.3ex}$\gBBBlo$ & -9.4226e10 & -3.9237e11 & -3.6124e11 & -4.5634e11 & -2.9688e11 \\
10 & $\dgBBBintz$ & -13.1528e10 & -0.5763e11 & -0.8561e11 & 0.0221e11 & -1.3046e11 \\
 & \rule[-1.2ex]{0pt}{0pt}$\gBBBint$ & -22.5754e10 & -4.5000e11 & -4.4685e11 & -4.5413e11 & -4.2734e11 \\ \hline
 & \rule{0pt}{3.3ex}$\gBBBlo$ & -2.1903e10 & -6.9987e10 & -6.5497e10 & -7.9359e10 & -5.5773e10 \\
12 & $\dgBBBintz$ & -2.5478e10 & -0.8479e10 & -1.2602e10 & 0.0410e10 & -1.9927e10 \\
 & \rule[-1.2ex]{0pt}{0pt}$\gBBBint$ & -4.7381e10 & -7.8466e10 & -7.8099e10 & -7.8950e10 & -7.5700e10 \\ \hline
 & \rule{0pt}{3.3ex}$\gBBBlo$ & -6.3777e9 & -1.6994e10 & -1.6078e10 & -1.8923e10 & -1.4032e10 \\
14 & $\dgBBBintz$ & -6.3591e9 & -0.1753e10 & -0.2606e10 & 0.0094e10 & -0.4226e10 \\
 & \rule[-1.2ex]{0pt}{0pt}$\gBBBint$ & -12.7368e9 & -1.8746e10 & -1.8683e10 & -1.8829e10 & -1.8258e10 \\ \hline
 & \rule{0pt}{3.3ex}$\gBBBlo$ & -2.1899e9 & -5.1112e9 & -4.8736e9 & -5.6147e9 & -4.3311e9 \\
16 & $\dgBBBintz$ & -1.9106e9 & -0.4591e9 & -0.6827e9 & 0.0258e9 & -1.1276e9 \\
 & \rule[-1.2ex]{0pt}{0pt}$\gBBBint$ & -4.1005e9 & -5.5703e9 & -5.5563e9 & -5.5889e9 & -5.4587e9 \\ \hline
 & \rule{0pt}{3.3ex}$\gBBBlo$ & -8.5278e8 & -1.7995e9 & -1.7259e9 & -1.9560e9 & -1.5551e9 \\
18 & $\dgBBBintz$ & -6.6137e8 & -0.1432e9 & -0.2130e9 & 0.0082e9 & -0.3567e9 \\
 & \rule[-1.2ex]{0pt}{0pt}$\gBBBint$ & -15.1416e8 & -1.9427e9 & -1.9389e9 & -1.9477e9 & -1.9118e9 \\ \hline
 & \rule{0pt}{3.3ex}$\gBBBlo$ & -3.6674e8 & -7.1482e8 & -6.8871e8 & -7.7045e8 & -6.2739e8 \\
20 & $\dgBBBintz$ & -2.5600e8 & -0.5107e8 & -0.7598e8 & 0.0296e8 & -1.2861e8 \\
 & \rule[-1.2ex]{0pt}{0pt}$\gBBBint$ & -6.2274e8 & -7.6589e8 & -7.6469e8 & -7.6749e8 & -7.5600e8 \\ \hline
 & \rule{0pt}{3.3ex}$\gBBBlo$ & -8.5092e7 & -1.4755e8 & -1.4310e8 & -1.5704e8 & -1.3249e8 \\
24 & $\dgBBBintz$ & -4.9506e7 & -0.0876e8 & -0.1304e8 & 0.0050e8 & -0.2242e8 \\
 & \rule[-1.2ex]{0pt}{0pt}$\gBBBint$ & -13.4598e7 & -1.5631e8 & -1.5615e8 & -1.5653e8 & -1.5490e8 \\ \hline
 & \rule{0pt}{3.3ex}$\gBBBlo$ & -8.4614e6 & -1.2722e7 & -1.2435e7 & -1.3328e7 & -1.1744e7 \\
32 & $\dgBBBintz$ & -3.6950e6 & -0.0566e7 & -0.0845e7 & 0.0029e7 & -0.1477e7 \\
 & \rule[-1.2ex]{0pt}{0pt}$\gBBBint$ & -12.1564e6 & -1.3288e7 & -1.3280e7 & -1.3298e7 & -1.3220e7 \\ \hline
 & \rule{0pt}{3.3ex}$\gBBBlo$ & -2.3106e5 & -2.9926e5 & -2.9478e5 & -3.0824e5 & -2.8428e5 \\
50 & $\dgBBBintz$ & -0.6497e5 & -0.0866e5 & -0.1308e5 & 0.0023e5 & -0.2300e5 \\
 & \rule[-1.2ex]{0pt}{0pt}$\gBBBint$ & -2.9603e5 & -3.0792e5 & -3.0785e5 & -3.0801e5 & -3.0728e5 \\ \hline
 & \rule{0pt}{3.3ex}$\gBBBlo$ & -1.4499e4 & -1.7472e4 & -1.7264e4 & -1.7846e4 & -1.6818e4 \\
70 & $\dgBBBintz$ & -0.2973e4 & -0.0381e4 & -0.0587e4 & -0.0009e4 & -0.1016e4 \\
 & \rule[-1.2ex]{0pt}{0pt}$\gBBBint$ & -1.7472e4 & -1.7853e4 & -1.7851e4 & -1.7856e4 & -1.7833e4 \\ \hline
 & \rule{0pt}{3.3ex}$\gBBBlo$ & -3.7575e3 & -4.4196e3 & -4.3694e3 & -4.5015e3 & -4.2704e3 \\
82 & $\dgBBBintz$ & -0.6750e3 & -0.0871e3 & -0.1369e3 & -0.0056e3 & -0.2326e3 \\
 & \rule[-1.2ex]{0pt}{0pt}$\gBBBint$ & -4.4325e3 & -4.5067e3 & -4.5064e3 & -4.5072e3 & -4.5030e3 \\ \hline
 & \rule{0pt}{3.3ex}$\gBBBlo$ & -1.3451e3 & -1.5609e3 & -1.5429e3 & -1.5874e3 & -1.5104e3 \\
92 & $\dgBBBintz$ & -0.2230e3 & -0.0294e3 & -0.0473e3 & -0.0031e3 & -0.0788e3 \\
 & \rule[-1.2ex]{0pt}{0pt}$\gBBBint$ & -1.5682e3 & -1.5903e3 & -1.5903e3 & -1.5905e3 & -1.5892e3
\end{tabular}
\end{ruledtabular}
\end{table*}

\begin{table*}
\renewcommand{\baselinestretch}{1}\normalsize
\caption[Third-order Zeeman effect, 2P3/2 state, m = 3/2]{\footnotesize Third-order Zeeman effect for the $^2P_{3/2}$, $m = 3/2$ state of Li-like ions in terms of the dimensionless coefficient $\protect\gBBB$. The leading-order term $\protect\gBBBlo$, the one-photon-exchange correction $\protect\dgBBBintz$, and their sum $\protect\gBBBint$ are given for the \protect\ZeemanPotentials{} potentials. \protect\ZeemanSpread{} \protect\ZeemanCubSym{}}
\label{tab:cub_2P3_3}
\scriptsize
\begin{ruledtabular}
\begin{tabular}{clS[table-format=-2.4e1]S[table-format=-1.4e1]S[table-format=-1.4e1]S[table-format=-1.4e1]S[table-format=-1.4e1]}
$Z$ & & {Coul} & {CH} & {KS} & {DS} & {DH} \\
\hline
 & \rule{0pt}{3.3ex}$\gBBBlo$ & -3.5231e4 & -7.8533e4 & -7.8728e4 & -7.9263e4 & -7.7569e4 \\
6 & $\dgBBBintz$ & -2.1004e4 & 0.4579e4 & 0.4283e4 & 0.5558e4 & 0.2843e4 \\
 & \rule[-1.2ex]{0pt}{0pt}$\gBBBint$ & -5.6235e4 & -7.3955e4 & -7.4445e4 & -7.3705e4 & -7.4726e4 \\ \hline
 & \rule{0pt}{3.3ex}$\gBBBlo$ & -1.9808e4 & -3.4929e4 & -3.4999e4 & -3.5214e4 & -3.4550e4 \\
8 & $\dgBBBintz$ & -0.8864e4 & 0.1527e4 & 0.1484e4 & 0.1873e4 & 0.0961e4 \\
 & \rule[-1.2ex]{0pt}{0pt}$\gBBBint$ & -2.8672e4 & -3.3402e4 & -3.3514e4 & -3.3341e4 & -3.3590e4 \\ \hline
 & \rule{0pt}{3.3ex}$\gBBBlo$ & -1.2669e4 & -1.9660e4 & -1.9693e4 & -1.9798e4 & -1.9477e4 \\
10 & $\dgBBBintz$ & -0.4540e4 & 0.0681e4 & 0.0676e4 & 0.0841e4 & 0.0432e4 \\
 & \rule[-1.2ex]{0pt}{0pt}$\gBBBint$ & -1.7210e4 & -1.8979e4 & -1.9017e4 & -1.8957e4 & -1.9045e4 \\ \hline
 & \rule{0pt}{3.3ex}$\gBBBlo$ & -8.7913e3 & -1.2587e4 & -1.2604e4 & -1.2664e4 & -1.2485e4 \\
12 & $\dgBBBintz$ & -2.6290e3 & 0.0360e4 & 0.0361e4 & 0.0446e4 & 0.0229e4 \\
 & \rule[-1.2ex]{0pt}{0pt}$\gBBBint$ & -11.4204e3 & -1.2227e4 & -1.2243e4 & -1.2217e4 & -1.2256e4 \\ \hline
 & \rule{0pt}{3.3ex}$\gBBBlo$ & -6.4531e3 & -8.7406e3 & -8.7514e3 & -8.7878e3 & -8.6784e3 \\
14 & $\dgBBBintz$ & -1.6567e3 & 0.2118e3 & 0.2146e3 & 0.2639e3 & 0.1350e3 \\
 & \rule[-1.2ex]{0pt}{0pt}$\gBBBint$ & -8.1098e3 & -8.5288e3 & -8.5369e3 & -8.5239e3 & -8.5434e3 \\ \hline
 & \rule{0pt}{3.3ex}$\gBBBlo$ & -4.9356e3 & -6.4198e3 & -6.4269e3 & -6.4508e3 & -6.3791e3 \\
16 & $\dgBBBintz$ & -1.1107e3 & 0.1346e3 & 0.1372e3 & 0.1684e3 & 0.0857e3 \\
 & \rule[-1.2ex]{0pt}{0pt}$\gBBBint$ & -6.0462e3 & -6.2852e3 & -6.2896e3 & -6.2824e3 & -6.2933e3 \\ \hline
 & \rule{0pt}{3.3ex}$\gBBBlo$ & -3.8951e3 & -4.9125e3 & -4.9174e3 & -4.9339e3 & -4.8844e3 \\
18 & $\dgBBBintz$ & -0.7807e3 & 0.0906e3 & 0.0927e3 & 0.1136e3 & 0.0576e3 \\
 & \rule[-1.2ex]{0pt}{0pt}$\gBBBint$ & -4.6758e3 & -4.8220e3 & -4.8246e3 & -4.8203e3 & -4.8269e3 \\ \hline
 & \rule{0pt}{3.3ex}$\gBBBlo$ & -3.1509e3 & -3.8785e3 & -3.8820e3 & -3.8939e3 & -3.8584e3 \\
20 & $\dgBBBintz$ & -0.5697e3 & 0.0636e3 & 0.0654e3 & 0.0801e3 & 0.0403e3 \\
 & \rule[-1.2ex]{0pt}{0pt}$\gBBBint$ & -3.7206e3 & -3.8149e3 & -3.8166e3 & -3.8139e3 & -3.8181e3 \\ \hline
 & \rule{0pt}{3.3ex}$\gBBBlo$ & -2.1815e3 & -2.5909e3 & -2.5928e3 & -2.5996e3 & -2.5794e3 \\
24 & $\dgBBBintz$ & -0.3304e3 & 0.0345e3 & 0.0357e3 & 0.0437e3 & 0.0217e3 \\
 & \rule[-1.2ex]{0pt}{0pt}$\gBBBint$ & -2.5118e3 & -2.5563e3 & -2.5571e3 & -2.5558e3 & -2.5578e3 \\ \hline
 & \rule{0pt}{3.3ex}$\gBBBlo$ & -1.2176e3 & -1.3844e3 & -1.3852e3 & -1.3880e3 & -1.3798e3 \\
32 & $\dgBBBintz$ & -0.1401e3 & 0.0131e3 & 0.0136e3 & 0.0168e3 & 0.0079e3 \\
 & \rule[-1.2ex]{0pt}{0pt}$\gBBBint$ & -1.3577e3 & -1.3714e3 & -1.3716e3 & -1.3712e3 & -1.3718e3 \\ \hline
 & \rule{0pt}{3.3ex}$\gBBBlo$ & -4.8592e2 & -5.2812e2 & -5.2831e2 & -5.2901e2 & -5.2695e2 \\
50 & $\dgBBBintz$ & -0.3729e2 & 0.0263e2 & 0.0278e2 & 0.0355e2 & 0.0138e2 \\
 & \rule[-1.2ex]{0pt}{0pt}$\gBBBint$ & -5.2321e2 & -5.2549e2 & -5.2553e2 & -5.2546e2 & -5.2556e2 \\ \hline
 & \rule{0pt}{3.3ex}$\gBBBlo$ & -2.3740e2 & -2.5250e2 & -2.5256e2 & -2.5281e2 & -2.5209e2 \\
70 & $\dgBBBintz$ & -0.1386e2 & 0.0064e2 & 0.0069e2 & 0.0096e2 & 0.0021e2 \\
 & \rule[-1.2ex]{0pt}{0pt}$\gBBBint$ & -2.5126e2 & -2.5186e2 & -2.5187e2 & -2.5185e2 & -2.5188e2 \\ \hline
 & \rule{0pt}{3.3ex}$\gBBBlo$ & -1.6723e2 & -1.7656e2 & -1.7660e2 & -1.7675e2 & -1.7631e2 \\
82 & $\dgBBBintz$ & -0.0872e2 & 0.0029e2 & 0.0032e2 & 0.0048e2 & 0.0003e2 \\
 & \rule[-1.2ex]{0pt}{0pt}$\gBBBint$ & -1.7595e2 & -1.7627e2 & -1.7628e2 & -1.7627e2 & -1.7629e2 \\ \hline
 & \rule{0pt}{3.3ex}$\gBBBlo$ & -1.2851e2 & -1.3509e2 & -1.3511e2 & -1.3522e2 & -1.3492e2 \\
92 & $\dgBBBintz$ & -0.0623e2 & 0.0014e2 & 0.0016e2 & 0.0027e2 & -0.0003e2 \\
 & \rule[-1.2ex]{0pt}{0pt}$\gBBBint$ & -1.3474e2 & -1.3495e2 & -1.3495e2 & -1.3495e2 & -1.3496e2
\end{tabular}
\end{ruledtabular}
\end{table*}

\begin{table*}
\renewcommand{\baselinestretch}{1}\normalsize
\caption[Second-order Zeeman effect: g-factor correction at 1 T]{\footnotesize The second-order Zeeman effect in Li-like ions represented as the $g$-factor correction $\protect\delta^{(2)} g = \protect\langle \protect\gBBint \protect\rangle\, \protect\mu_B B/(m_e c^2) / m$ at the field $B = 1$~T. The value $\protect\langle \protect\gBBint \protect\rangle$ obtained with the \protect\ZeemanReference{} potential is used; the uncertainty in parentheses is the half-spread of the results obtained with the \protect\ZeemanScreening{} potentials. Since $g^{(2)}(-m) = g^{(2)}(m)$, the levels with $\pm m$ are shifted by the same amount, so the corresponding $g$-factor correction has opposite signs for them; the upper (lower) sign corresponds to positive (negative) $m$. The correction at the field of $\beta$~T is obtained by multiplication by $\beta$.}
\label{tab:dg_quad}
\scriptsize
\begin{ruledtabular}
\begin{tabular}{cS[table-format=\pm1.3(1)e-1]S[table-format=\pm1.3(1)e-1]S[table-format=\pm1.3(1)e-1]S[table-format=\pm1.3(1)e-1]}
$Z$ & {$^2S_{1/2}$} & {$^2P_{1/2}$} & {$^2P_{3/2}$} & {$^2P_{3/2}$} \\
 & {$m = \pm 1/2$} & {$m = \pm 1/2$} & {$m = \pm 1/2$} & {$m = \pm 3/2$} \\
\hline
6 & \pm 2.70(4)e-6 & \mp 1.84(4)e-3 & \pm 1.84(4)e-3 & \pm 9.8(1)e-7 \\
8 & \pm 1.32(1)e-6 & \mp 3.80(4)e-4 & \pm 3.82(4)e-4 & \pm 4.41(2)e-7 \\
10 & \pm 7.80(3)e-7 & \mp 1.234(9)e-4 & \pm 1.246(9)e-4 & \pm 2.512(8)e-7 \\
12 & \pm 5.15(2)e-7 & \mp 5.13(2)e-5 & \pm 5.20(2)e-5 & \pm 1.621(4)e-7 \\
14 & \pm 3.647(8)e-7 & \mp 2.494(9)e-5 & \pm 2.545(9)e-5 & \pm 1.132(2)e-7 \\
16 & \pm 2.717(4)e-7 & \mp 1.351(4)e-5 & \pm 1.389(4)e-5 & \pm 8.35(1)e-8 \\
18 & \pm 2.100(3)e-7 & \mp 7.93(2)e-6 & \pm 8.21(2)e-6 & \pm 6.406(6)e-8 \\
20 & \pm 1.671(2)e-7 & \mp 4.938(8)e-6 & \pm 5.165(8)e-6 & \pm 5.069(4)e-8 \\
24 & \pm 1.127(1)e-7 & \mp 2.191(3)e-6 & \pm 2.343(2)e-6 & \pm 3.397(2)e-8 \\
32 & \pm 6.059(2)e-8 & \mp 6.090(4)e-7 & \pm 6.902(4)e-7 & \pm 1.820(1)e-8 \\
50 & \pm 2.267(1)e-8 & \mp 7.843(2)e-8 & \pm 1.089(1)e-7 & \pm 6.923(1)e-9 \\
70 & \pm 1.022(1)e-8 & \mp 1.385(1)e-8 & \pm 2.782(1)e-8 & \pm 3.270(1)e-9 \\
82 & \pm 6.748(1)e-9 & \mp 5.255(1)e-9 & \pm 1.465(1)e-8 & \pm 2.261(1)e-9 \\
92 & \pm 4.844(1)e-9 & \mp 2.249(1)e-9 & \pm 9.139(1)e-9 & \pm 1.710(1)e-9
\end{tabular}
\end{ruledtabular}
\end{table*}

\begin{table*}
\renewcommand{\baselinestretch}{1}\normalsize
\caption[Third-order Zeeman effect: g-factor correction at 1 T]{\footnotesize The third-order Zeeman effect in Li-like ions represented as the $g$-factor correction $\protect\delta^{(3)} g = \protect\langle \protect\gBBBint \protect\rangle\, [\protect\mu_B B/(m_e c^2)]^2 / m$ at the field $B = 1$~T. The value $\protect\langle \protect\gBBBint \protect\rangle$ obtained with the \protect\ZeemanReference{} potential is used; the uncertainty in parentheses is the half-spread of the results obtained with the \protect\ZeemanScreening{} potentials. This correction is the same for $\pm m$. The correction at the field of $\beta$~T is obtained by multiplication by $\beta^2$.}
\label{tab:dg_cub}
\scriptsize
\begin{ruledtabular}
\begin{tabular}{cS[table-format=-1.3(1)e-2]S[table-format=1.3(1)e-2]S[table-format=-1.3(1)e-2]S[table-format=-1.3(1)e-2]}
$Z$ & {$^2S_{1/2}$} & {$^2P_{1/2}$} & {$^2P_{3/2}$} & {$^2P_{3/2}$} \\
 & {$m = \pm 1/2$} & {$m = \pm 1/2$} & {$m = \pm 1/2$} & {$m = \pm 3/2$} \\
\hline
6 & -9.0(1)e-16 & 2.5(2)e-6 & -2.5(2)e-6 & -6.37(4)e-16 \\
8 & -4.33(3)e-16 & 1.07(5)e-7 & -1.07(5)e-7 & -2.87(1)e-16 \\
10 & -2.54(1)e-16 & 1.15(3)e-8 & -1.15(3)e-8 & -1.627(4)e-16 \\
12 & -1.670(5)e-16 & 2.00(4)e-9 & -2.00(4)e-9 & -1.047(2)e-16 \\
14 & -1.180(2)e-16 & 4.80(7)e-10 & -4.79(7)e-10 & -7.303(8)e-17 \\
16 & -8.77(1)e-17 & 1.43(2)e-10 & -1.43(2)e-10 & -5.380(5)e-17 \\
18 & -6.770(8)e-17 & 4.98(5)e-11 & -4.98(5)e-11 & -4.127(3)e-17 \\
20 & -5.378(5)e-17 & 1.96(1)e-11 & -1.96(1)e-11 & -3.265(2)e-17 \\
24 & -3.620(2)e-17 & 4.01(2)e-12 & -4.01(2)e-12 & -2.187(1)e-17 \\
32 & -1.943(1)e-17 & 3.41(1)e-13 & -3.41(1)e-13 & -1.173(1)e-17 \\
50 & -7.261(1)e-18 & 7.897(9)e-15 & -7.900(9)e-15 & -4.496(1)e-18 \\
70 & -3.277(1)e-18 & 4.567(2)e-16 & -4.581(3)e-16 & -2.155(1)e-18 \\
82 & -2.169(1)e-18 & 1.148(1)e-16 & -1.156(1)e-16 & -1.508(1)e-18 \\
92 & -1.561(1)e-18 & 4.031(1)e-17 & -4.081(2)e-17 & -1.154(1)e-18
\end{tabular}
\end{ruledtabular}
\end{table*}

\end{document}